\documentclass[11pt, a4paper,preprintnumbers]{article}
\pdfoutput=1

\usepackage{jheppub}
\usepackage{graphicx,amsmath,amssymb}
\usepackage{float}

\def\dd{\textrm{d}}

\def\Disc{\textrm{Disc}}

\preprint{LAPTH-067/26}

\title{Regge residues and a limit curve of zeros in meromorphic scattering amplitudes}
\author[a]{Baptiste Guilleminot}
\author[a]{and Piotr Tourkine}
\affiliation[a]{LAPTh, CNRS et Universit\'e Savoie Mont-Blanc, 9 Chemin de Bellevue,\\ F-74941 Annecy, France}

\abstract{In this article, we study the Regge residues of meromorphic
  scattering amplitudes, with the Veneziano amplitude as our main
  example. From the Froissart--Gribov formula, we obtain a closed-form
  expression for all its Regge residues, as explicit finite sums of
  generalized Bernoulli polynomials. They give all the couplings
  between the external states and the string states in one formula,
  and continue them to non-integer values.

  We then study the residues at large order. Unitarity gives an upper
  bound on the exponential growth of the couplings at large mass and
  spin; a saddle point of an exact integral representation of the
  residues which we derived in the first part of the paper gives the
  same function, and the exact couplings agree with it. In our
  numerical tests the zeros of the Veneziano residue polynomials all
  have negative real part. After rescaling, we find that most of them
  approach a limit curve. We identify this curve as the
  locus where two saddle-point contributions have equal modulus, the
  two saddles being selected numerically.

  We also derive the Virasoro--Shapiro residues and propose a formula
  for the Matsuda residues. We observe numerically that their rescaled
  zeros also accumulate on curves, of different shapes. This opens a
  new remarkable geometrical observable in the deep spectrum of
  meromorphic amplitudes.}

\begin{document}

\maketitle

\section{Introduction}

The Veneziano amplitude occupies a special place in high-energy
physics. Originally proposed~\cite{Veneziano:1968yb} as an explicit
realization of duality~\cite{Dolen:1967zz,Dolen:1967jr} and crossing
symmetry for a mesonic process ($\pi\pi\to\pi\omega$), it was later
understood as the tree-level scattering amplitude of open
strings~\cite{Nambu:1969se,Susskind:1970xm,Nielsen:1970}.

The Veneziano amplitude is the prototype of a broader class of
amplitudes known as dual models: meromorphic amplitudes with
infinitely many exchanges and soft high-energy behaviour. Because they
can be analysed exactly, such amplitudes have recently become a
testing ground for the S-matrix bootstrap, from their unitarity and
uniqueness properties to deformations of string
amplitudes~\cite{Arkani-Hamed:2022gsa,Cheung:2022mkw,Geiser:2022exp,Figueroa:2022onw,Bhardwaj:2022lbz,Jepsen:2023sia,Cheung:2023adk,Maldacena:2022ckr,Chen:2022shl,Cheung:2023uwn,Arkani-Hamed:2023jwn,Berman:2023jys,Haring:2023zwu,Saha:2024qpt,Eckner:2024ggx,Eckner:2024pqt,Berman:2024wyt,Albert:2024yap,Cheung:2024uhn,Cheung:2024obl,Bhat:2024agd,Berman:2024kdh,Berman:2024owc,Berman:2024eid,Arkani-Hamed:2024nzc,Bhat:2025zex,Berman:2025owb,Cheung:2025tbr,Komatsu:2025onf,Huang:2025icl,Elvang:2026pmc,Bocchia:2026kew,Berman:2026jkx,Huang:2026dst}.

The spectrum of the Veneziano amplitude is characterized by an
infinite set of linear Regge trajectories, $\alpha_k(t)=\alpha't-k$
with $k\ge0$, corresponding to the exchange of higher-spin excitations
of the string. Together with the Regge residues $\beta_k(t)$, they
describe the high-energy limit of the amplitude, roughly as
\begin{equation}
  A(s,t)\sim \beta_0(t)(-s)^{\alpha_0(t)}+\beta_1(t)(-s)^{\alpha_1(t)}+\dots\qquad s\to\infty,\ t\ \mathrm{fixed}.
\end{equation}
The same functions $\alpha_k(t)$ and $\beta_k(t)$ also encode exactly the
finite-energy data. Assume that the amplitude decays as $s\to\infty$
for some $t$ (\textit{duality} assumption). Then an
\textit{unsubtracted} dispersion relation writes it as a sum over its
poles,
\begin{equation}
  A(s,t)=\sum_{n=0}^{\infty}\frac{1}{m_n^2-s}\sum_{J=0}^{n}c_{n,J}\,
  P_J^{(d)}\!\left(1+\frac{2t}{m_n^2}\right),
  \qquad m_n^2=n/\alpha'\,,
  \label{eq:intro-dispersion}
\end{equation}
which exchanges states of mass $m_n$ and spin $J\le n$ with couplings
$c_{n,J}$, where the $P_J^{(d)}(z)$ are the Gegenbauer polynomials in
$d$ dimensions (see Section~\ref{sec:method}). Each exchanged state
sits on a Regge trajectory: the state of spin $J=n-k$ lies on
$\alpha_k(t)$ such that $n-k=\alpha_k(m_n^2)$, and its coupling is the
value of the residue at that point,
$c_{n,n-k}=n^{(d)}_{n-k}\,\beta_k(n)$ (see
Eq.~\eqref{eq:c-beta-relation}). Unitarity amounts to the positivity
of the couplings, $c_{n,J}\ge0$, since $c_{n,J}$ is the square of the
coupling between the external scalars and the exchanged state. The
spectrum is thus fixed by the trajectories $\alpha_k(t)$, and the
couplings by the residues $\beta_k(t)$. Note that a single residue
function encodes the couplings of infinitely many states on that
trajectory.

This observation is at the origin of the Regge bootstrap proposed by
Mandelstam~\cite{Mandelstam:1968zza}, which was recently revisited
in~\cite{Eckner:2024ggx} as a strategy to construct amplitudes with
curved Regge trajectories.\footnote{An interesting example is provided
  by scattering on the Coulomb branch of planar $\mathcal N=4$ super
  Yang--Mills theory, where the leading and first subleading
  trajectories were computed at finite coupling using
  integrability~\cite{Alday:2025pmg}.}

In~\cite{Eckner:2024ggx}, the Regge residues were observed to have
several interesting properties for the Veneziano amplitude. In
particular, it was conjectured that they satisfy a property called
super-unitarity, a continuation of positivity to non-integer
$n$.\footnote{More precisely, the residues are not only positive at
  the integers: they are built from polynomials with positive
  coefficients, which is stronger than positivity at the integers and
  in between. We do not prove this property in this paper.}

In this paper, we study these Regge residues. Building on the
techniques of~\cite{Eckner:2024ggx}, we first derive a closed-form
expression for the residues $\beta_k(t)$ of the Veneziano amplitude
in arbitrary dimension, as finite sums of generalized Bernoulli polynomials. This formula was
derived in the spring of 2025 during a Master's
internship~\cite{M1-internship-Baptiste} and is one of the main
results of the paper.
After completion of this work, we became aware that similar
expressions for the residues of all the daughter trajectories had
been obtained long ago for the Veneziano--Lovelace amplitude in four
dimensions~\cite{Drago:1969hx,Fivel:1969ap,Joshi:1969gan}.
We also provide an integral representation for the sum. 

Then, we show that unitarity bounds the exponential growth rate of the
couplings $c_{n,J}$ at large $n$ and $J$ by the Legendre transform of
the fixed-angle exponent of Gross and Mende,
Eq.~\eqref{eq:G-couplings}. A saddle point of the integral
representation of the residues gives the same function, and the exact
couplings agree with it.

Finally, we find that most zeros of the shifted residue polynomials,
once rescaled, accumulate on a limit curve in the complex plane. We
first review how such a curve arises for the truncated exponential
(the Szeg\H{o} curve).
For the Veneziano amplitude, we face the following difficulty. There
are infinitely many saddle points, and we do not know a priori which
ones contribute to the integral. We were able to identify them
numerically, with the help of AI, and leave the analytical study for
future work.

To our knowledge, such collective behaviours of zeros while
reminiscent of considerations
in~\cite{Caron-Huot:2016icg,Haring:2023zwu}, have not been observed
before for scattering amplitudes.  We find the structure of these
limit curves remarkable, and it would be fascinating to understand how
much dynamics they carry and to test this observable in other
contexts.

We finally generalize the residues and the study of their zeros to the
Virasoro--Shapiro amplitude and to the Matsuda amplitude recently
studied in~\cite{Haring:2023zwu}. For these and for the Veneziano
amplitude, we provide a Mathematica notebook comparing the formulae
with the residues obtained by explicit partial-wave projection to high
order.

The paper is organized as follows. In Sec.~\ref{sec:residues}, we
review the extraction of Regge poles from the Froissart--Gribov
projection and derive the formula for the residues and its integral
representation. In Sec.~\ref{sec:limit-curve}, we study the growth of
the couplings and the limit curve of the zeros. In
Sec.~\ref{sec:other-amplitudes}, we turn to the Virasoro--Shapiro and
Matsuda amplitudes. We conclude in Sec.~\ref{sec:conclusion}.

\section{Explicit formula for Regge residues}
\label{sec:residues}

\subsection{Review: Regge residues from the Froissart--Gribov
  projection}
\label{sec:method}

In this section we review how the Regge residues are extracted from
the Froissart--Gribov projection, following~\cite{Eckner:2024ggx}. The
review ends with Eq.~\eqref{eq:FG-condensed}.

\subsubsection{Couplings}
\label{sec:couplings-def}

We work in units where the Regge slope is one, $\alpha'=1$, and set
the mass $m$ of the external scalars to $m^2=0$ for notational ease,
but it can be reinserted everywhere easily if one decides to study the
massive case. The (simplified\footnote{The true amplitude would have
  an extra $+1$ in the argument in the denominator.}) Veneziano
amplitude reads
\begin{equation}
  A(s,t)
  =
  \frac{\Gamma(-s)\Gamma(-t)}{\Gamma(-s-t)}\,.
  \label{eq:vene-ampl}
\end{equation}
It is meromorphic, with simple poles at all integers
$s=m_n^2:=n\in\mathbb N$ (and symmetrically in $t$), whose residues
are Pochhammer symbols:
\begin{equation}
  A(s,t)\underset{s\to n}{\sim}\frac{1}{n-s}\,\frac{(t+1)_n}{n!}\,,
  \qquad
  \frac{(t+1)_n}{n!}=\frac{(t+1)(t+2)\cdots(t+n)}{n!}\,.
  \label{eq:vene-residue}
\end{equation}
For $\mathrm{Re}\,t<0$ the amplitude decays in the Regge limit ($t$
fixed, $s\to\infty$), see Eq.~\eqref{eq:regge-Stirling} below, and is
given by the unsubtracted fixed-$t$ dispersion relation
\begin{equation}
  A(s,t)=\sum_{n=0}^{\infty}\frac{(t+1)_n}{n!}\,\frac{1}{n-s}\,,
  \qquad \mathrm{Re}\,t<0\,,
  \label{eq:vene-dispersion}
\end{equation}
The residue at $s=n$ is a polynomial of degree $n$ in $t$, which can
be decomposed on Gegenbauer polynomials in dimension
$d$~\cite{Caron-Huot:2016icg}. In the conventions
of~\cite{Correia:2020xtr}, they  read
\begin{equation}
  P_J^{(d)}(z)
  =
  {}_2F_1\left(
  -J,J+d-3,\frac{d-2}{2},\frac{1-z}{2}
  \right)\,,
  \qquad P_J^{(d)}(1)=1\,,
  \label{eq:gegenbauer-normalized}
\end{equation}
with $z=1+2t/n$ the cosine of the scattering angle in the
$s$-channel at the pole $s=n$.\footnote{The massless term $n=0$ needs to be treated
  separately, it has only spin $0$ in our conventions so it poses no
  issue.} The $P_J^{(d)}(z)$ satisfy orthogonality relations:
\begin{equation}
  \frac12\int_{-1}^{1}dz\,(1-z^2)^{\frac{d-4}{2}}P_J^{(d)}(z)P_{J'}^{(d)}(z)
  =\frac{\delta_{JJ'}}{{\cal N}_d\,n_J^{(d)}}\,,
  \qquad
  n_J^{(d)}=\frac{(4\pi)^{\frac d2}(d+2J-3)\Gamma(d+J-3)}{\pi\,\Gamma\left(\frac{d-2}{2}\right)\Gamma(J+1)}\,,
  \label{eq:gegenbauer-orthogonality}
\end{equation}
with
${\cal
  N}_d=\frac{(16\pi)^{\frac{2-d}{2}}}{\Gamma\left(\frac{d-2}{2}\right)}$.
Decomposing the residue of Eq.~\eqref{eq:vene-residue} on
  these polynomials defines the couplings $c_{n,J}$ of the Veneziano
  amplitude,
\begin{equation}
  \frac{(t+1)_n}{n!}=\sum_{J=0}^{n}c_{n,J}\,P_J^{(d)}\!\left(1+\frac{2t}{n}\right),
  \label{eq:vene-cnJ}
\end{equation}
and Eq.~\eqref{eq:vene-dispersion} becomes the sum over
  exchanged states of mass $m_n^2=n$ and spin $J\le n$ of
  Eq.~\eqref{eq:intro-dispersion}. The $n=0$ term is the exchange of a
  massless scalar, $c_{0,0}=1$. By Eq.~\eqref{eq:gegenbauer-orthogonality}, the couplings
are given by
\begin{equation}
  \label{eq:cnj-projection}
  c_{n,J}= \frac{{\cal N}_d}{2}\, n_J^{(d)} \int_{-1}^1 \dd z\,
  (1-z^2)^{\frac{d-4}{2}}\,
  \frac{\big(1+\frac n2(z-1)\big)_n}{n!}\, P_J^{(d)}(z)\,.
\end{equation}
For instance, at the first massive level $n=1$,
$t+1=\frac12+\frac12\left(1+2t\right)$, i.e.\
$c_{1,0}=c_{1,1}=\frac12$ in any $d$. At $n=2$, one finds
$c_{2,0}=\frac{1}{2(d-1)}$, $c_{2,1}=\frac12$ and
$c_{2,2}=\frac{d-2}{2(d-1)}$.

Since we are at tree-level, unitarity implies $c_{n,J}\ge0$. By the
$s\leftrightarrow t$ symmetry of Eq.~\eqref{eq:vene-ampl}, the same
couplings appear at the $t$-channel poles, where they are related to
the Regge residues below.

\subsubsection{Regge poles and residues}
\label{sec:regge-poles}

Regge poles are poles in the analytically continued spin of the
partial waves. In the $t$-channel, the cosine of the scattering angle
is $z=1+2s/t$, and denoting $f_J$ the partial waves, the partial wave
expansion reads
\begin{equation}
  A(s,t)
  =
  \sum_{J=0}^{+\infty} n_J^{(d)} f_J(t)\,
  P_J^{(d)}(z)\,,
  \qquad
  z=1+\frac{2s}{t}\,,
  \label{eq:pwe-d}
\end{equation}
The orthogonality relation Eq.~\eqref{eq:gegenbauer-orthogonality}
inverts it as
\begin{equation}
  f_J(t)=\frac{{\cal N}_d}{2}\int_{-1}^1dz\,(1-z^2)^{\frac{d-4}{2}}P_J^{(d)}(z)\,A(s(z),t)\,,
  \qquad
  s(z)=\frac{t}{2}(z-1)\,.
  \label{eq:f-def}
\end{equation}
This projection is not the right one to continue in $J$ (see standard
Regge theory textbooks such as~\cite{Collins:1977jy}) and one should
instead use the Froissart--Gribov projection defined below. Taking $J$
complex in Eq.~\eqref{eq:f-def} differs from the Froissart--Gribov
projection by terms proportional to $\sin(\pi J)$, which diverge
exponentially in the complex plane.
A Regge pole is a pole of $f_J(t)$ at $J=\alpha(t)$,
\begin{equation}
  f_J(t)
  \underset{J\to \alpha(t)}{\sim}
  \frac{\beta(t)}{J-\alpha(t)}\,.
  \label{eq:def-regge-residue}
\end{equation}
The function $\alpha(t)$ is the Regge trajectory and $\beta(t)$ its
residue. Since we work in the narrow-width (meromorphic)
approximation, the $\alpha$ and $\beta$ functions are real functions,
which are found to be analytic in the examples we study.

By the usual Sommerfeld--Watson contour argument, such poles
contribute to the amplitude as
\begin{equation}
  A(s,t)
  =
  -\pi
  \sum_k
  n_{\alpha_k(t)}^{(d)}
  \beta_k(t)
  \frac{P_{\alpha_k(t)}^{(d)}(-z)}
  {\sin \pi \alpha_k(t)}
  +
  A_{\rm bg}(s,t)\,,
  \label{eq:regge-expansion}
\end{equation}
where $A_{\rm bg}$ is the background integral. Here we do not have a
left cut (no $u$-channel poles in Eq.~\eqref{eq:vene-ampl}), so we do
not have to include signature factors.\footnote{Below, when we treat
  the Virasoro--Shapiro amplitude, we need to use signatured poles: in
  the presence of a $u$-cut there are not one but two distinct
  analytic continuations, because of a factor $(-1)^J$ coming from the
  $u$-cut, which diverges exponentially. Signature replaces the
  pathological $\exp(i \pi J)$ by $\pm1$. This is a perfectly standard
  procedure in Regge theory.}
Since $P_J^{(d)}(-z)$ grows like $z^J$ at large $z$, a Regge pole
contributes a power $s^{\alpha(t)}$ to the Regge limit $s\to\infty$ at
fixed $t$. For the Veneziano amplitude, Stirling's formula gives, for
$|s|\to\infty$ away from the positive real axis where the poles sit,
\begin{equation}
  A(s,t)\sim\Gamma(-t)\,(-s)^{t}\Big(1+O(1/s)\Big)\,.
  \label{eq:regge-Stirling}
\end{equation}
so that the leading trajectory is $\alpha_0(t)=t$. The daughter
trajectories, $\alpha_k(t)=t-k$ with $k\ge1$, are hidden in the
$O(1/s)$ corrections; we recover them in
Eq.~\eqref{eq:vene-trajectories} below.

Eq.~\eqref{eq:regge-expansion} relates the trajectories and residues
to the masses and couplings of the exchanged particles.
At $t=n$, the trajectory $\alpha_k(t)$ passes through the integer spin
$J=n-k$, and its Regge pole reproduces the ordinary pole of the
amplitude at $t=n$. By the $s\leftrightarrow t$ symmetry of
  Eq.~\eqref{eq:vene-ampl}, its residue is $(s+1)_n/n!$, and by
  Eq.~\eqref{eq:vene-cnJ} with $s$ in place of $t$, the latter reads
\begin{equation}
  A(s,t)
  \underset{t\to n}{\sim}
  \frac{1}{n-t}
  \sum_{J=0}^{n} c_{n,J}
  P_J^{(d)}\left(1+\frac{2s}{n}\right)\,.
  \label{eq:ordinary-pole-expansion}
\end{equation}
Near $t=n$, we have $\sin\pi\alpha_k(t)\simeq(-1)^{n-k}\pi(t-n)$,
$P_{n-k}^{(d)}(-z)=(-1)^{n-k}P_{n-k}^{(d)}(z)$ and $z=1+2s/n$, so the
$k$-th term of Eq.~\eqref{eq:regge-expansion} becomes
$n_{n-k}^{(d)}\beta_k(n)P_{n-k}^{(d)}(1+2s/n)/(n-t)$. Comparing with
Eq.~\eqref{eq:ordinary-pole-expansion} at $J=n-k$, the residue of the
$k$-th trajectory obeys
\begin{equation}
  c_{n,n-k}
  =
  n_{n-k}^{(d)}\,\beta_k(n)\,.
  \label{eq:c-beta-relation}
\end{equation}
This is Eq.~(7) of~\cite{Eckner:2024ggx}, written there in $d=4$
with the prefactor $16\pi^2(2J+1)$ instead of
$n_J^{(4)}=16\pi(2J+1)$: their $\beta_k(t)$ is ours divided by $\pi$.
Thus positivity of the exchanged couplings is translated into
positivity properties of the functions $\beta_k(t)$ at positive
integer values of $t$.

\subsubsection{Froissart--Gribov projection}
\label{sec:regge-resid-extr}

The Froissart--Gribov projection expresses the partial waves in terms
of the discontinuity in the crossed channel. We define the
discontinuity of a function across the real axis by
\begin{equation}
  \Disc_x F(x)=\frac{F(x+i0)-F(x-i0)}{2i}\,.
  \label{eq:Disc-def}
\end{equation}
The derivation has two steps, reviewed
in~\cite{Correia:2020xtr}. Firstly, the Gegenbauer polynomial is the
discontinuity of the Legendre function of the second kind, defined by
\begin{equation}
  Q_J^{(d)}(z)
  =
  \frac{\sqrt\pi\,\Gamma(J+1)\,\Gamma\left(\frac{d-2}{2}\right)}
  {2^{J+1}\,\Gamma\left(J+\frac{d-1}{2}\right)}\,
  \frac{1}{z^{J+d-3}}\,
  {}_2F_1\left(
  \frac{J+d-3}{2},
  \frac{J+d-2}{2},
  J+\frac{d-1}{2},
  \frac{1}{z^2}
  \right)\,,
  \label{eq:QJ-def}
\end{equation}
Namely,
$\Disc_z\big[(z^2-1)^{\frac{d-4}{2}}Q_J^{(d)}(z)\big]=-\frac{\pi}{2}(1-z^2)^{\frac{d-4}{2}}P_J^{(d)}(z)$
for $-1<z<1$, so that the integral over $[-1,1]$ in
Eq.~\eqref{eq:f-def} becomes a contour integral encircling the
segment $[-1,1]$.
Secondly, we deform this contour to large $|z|$. Since
$(z^2-1)^{\frac{d-4}{2}}Q_J^{(d)}(z)\sim z^{-J-1}$ and, by
Eq.~\eqref{eq:regge-Stirling}, $A(s(z),t)$ grows at most like $z^{t}$,
the arc at infinity can be dropped for
$\mathrm{Re}\,J>\mathrm{Re}\,t$. The contour then wraps the
singularities of $A(s(z),t)$, which for $t>0$ are the $s$-channel poles
on $z>1$. This gives
\begin{equation}
  f_J(t)
  =
  \frac{{\cal N}_d}{\pi}
  \int_{1}^{+\infty}dz\,
  (z^2-1)^{\frac{d-4}{2}}\,Q_J^{(d)}(z)\,
  \Disc_s A(s(z),t)\,,
  \label{eq:FG-QJ}
\end{equation}
valid for $\mathrm{Re}\,J>\mathrm{Re}\,t$, and its analytic
continuation in $J$ defines the partial waves at non-integer
spin.\footnote{The massless pole $s=0$ sits at the endpoint $z=1$. We
  leave it out: the Regge poles come from the region $z\to\infty$, to
  which it does not contribute.}
Compared with eq.~(2.49) of~\cite{Correia:2020xtr}, only one of the
two cuts contributes, since the Veneziano amplitude has no $u$-channel
cut; in particular there is no factor of $2$ from combining them.

For the asymptotic analysis below it is convenient to absorb the
measure factor into the hypergeometric function, using the Euler
transformation
${}_2F_1(a,b,c,x)=(1-x)^{c-a-b}\,{}_2F_1(c-a,c-b,c,x)$.
Eq.~\eqref{eq:FG-QJ} then takes the condensed form
\begin{equation}
  f_J(t)
  =
  {\cal K}_d(J)
  \int_{1}^{+\infty}
  \frac{dz}{z^{J+1}}\,
  {}_2F_1\left(
  \frac{J+1}{2},
  \frac{J+2}{2},
  J+\frac{d-1}{2},
  \frac{1}{z^2}
  \right)
  \Disc_s A(s(z),t)\,,
  \label{eq:FG-condensed}
\end{equation}
where we introduced
\begin{equation}
  {\cal K}_d(J)
  =
  \frac{\pi^{\frac{1-d}{2}}\Gamma(J+1)}
  {2^{J+2d-3}\Gamma\left(J+\frac{d-1}{2}\right)}\,.
  \label{eq:Kd-def}
\end{equation}

\subsection{Generalized Bernoulli polynomials and the residues}
\label{sec:Gen-Bernoulli}

We now extract the Regge residues for the Veneziano amplitude. Let us
first explain the general logic: the Regge poles and their residues
come from the large-$z$ tail of the integral in
Eq.~\eqref{eq:FG-condensed}.
At fixed real $t>0$, the discontinuity of Eq.~\eqref{eq:vene-ampl} is
a sum of delta functions at the poles,
$\Disc_sA=\pi\sum_n\delta(s-n)\,(t+1)_n/n!$, so that
Eq.~\eqref{eq:FG-condensed} is really a sum over the poles
$z_n=1+2n/t$. As e.g. in \cite{Caron-Huot:2016icg}, we replace it by
the integral of a smooth function $D(s,t)$ that interpolates the
residues, $D(n,t)=\pi(t+1)_n/n!$.  Writing Eq.~\eqref{eq:vene-ampl}
with the Gamma reflection formula as
$A(s,t)=-\pi\,\frac{\sin\pi(s+t)}{\sin\pi s\,\sin\pi
  t}\,\frac{\Gamma(s+t+1)}{\Gamma(s+1)\Gamma(t+1)}$, the sines encode
the poles, and the residues are interpolated by
\begin{equation}
  D(s,t)
  =
  \frac{\pi\,\Gamma(t+s+1)}
  {\Gamma(t+1)\Gamma(s+1)}\,.
  \label{eq:vene-disc}
\end{equation} 
This replacement only changes terms regular in $J$, since a sum
$\sum_{n\ge1}g(n)$ and an integral $\int_1^\infty dn\, g(n)$ of a
function with a power-law expansion at large $n$ have the same poles
(e.g.\ $\sum_{n\ge1}n^{-w}=\zeta(w)$ and $\int_1^\infty dn\,n^{-w}$
both have a simple pole at $w=1$, with residue one). The Regge poles
and residues are therefore unaffected.

Consider now the asymptotic expansion of the integrand at large $z$,
which we denote by $\approx$,
\begin{equation}
  {\cal K}_d(J)\,
  {}_2F_1\left(
  \frac{J+1}{2},
  \frac{J+2}{2},
  J+\frac{d-1}{2},
  \frac{1}{z^2}
  \right)
  D(s(z),t)
  \approx
  \sum_{k=0}^{+\infty}
  \tilde\beta_k(J,t)\,
  z^{t-k}\,.
  \label{eq:large-z-integrand}
\end{equation}
Each term of this expansion, integrated at large $z$, gives a
  pole in $J$,
\begin{equation}
  \tilde\beta_k(J,t)
  \int_1^\infty dz\, z^{t-k-J-1}
  =
  \frac{\tilde\beta_k(J,t)}{J-(t-k)}\,,
  \label{eq:FG-poles-from-tail}
\end{equation}
where the integral converges for
  $\mathrm{Re}\,J>\mathrm{Re}\,t-k$ and is continued in $J$.
The poles of the partial wave are thus at $J=t-k$, with residue
  $\tilde\beta_k(t-k,t)$, as in~\cite{Eckner:2024ggx}.
Here $t$ is not an integer smaller than $k$, for which $\Gamma(J+1)$
  in ${\cal K}_d(J)$, Eq.~\eqref{eq:Kd-def}, has a pole at $J=t-k$;
  the residues $\beta_k(t)$ obtained below are continued in $t$.
These are the well-known leading and daughter trajectories of the
Veneziano amplitude,
\begin{equation}
  \alpha_k(t)=t-k\,,
  \qquad
  k=0,1,2,\ldots
  \label{eq:vene-trajectories}
\end{equation}
and their residues are
\begin{equation}
  \beta_k(t)
  =
  \tilde\beta_k(t-k,t)\,.
  \label{eq:beta-from-betatilde}
\end{equation}
Computing the Regge residues $\beta_k(t)$ then amounts to performing the
expansion of Eq.~\eqref{eq:large-z-integrand}. The integrand is a
product of two factors, which we expand in turn.

The expansion of $D(s(z),t)$ at large $z$, with $s=\frac{t}{2}(z-1)$,
involves the generalized Bernoulli polynomials $B_m^{(\mu)}(x)$, which
play a central role in our final formula. They are defined by the
generating series~\cite{Norlund:1924},~\cite[Eq.~24.16.1]{DLMF}
\begin{equation}
  e^{xy}
  \left(\frac{y}{e^y-1}\right)^\mu
  =
  \sum_{m=0}^{+\infty}
  B_m^{(\mu)}(x)\frac{y^m}{m!}\,,
  \label{eq:gen-bernoulli-def}
\end{equation}
Applying~\cite[Eqs.~5.11.13 and~5.11.17]{DLMF} to the Gamma
ratio in Eq.~\eqref{eq:vene-disc} with large variable $zt/2$ and shifts
$1+t/2$ and $1-t/2$, and using the reflection identity
$B_m^{(t+1)}(1+t/2)=(-1)^m B_m^{(t+1)}(t/2)$ from
Eq.~\eqref{eq:gen-bernoulli-def}, we find
\begin{equation}
  D(s(z),t)
  \approx
  \frac{\pi\left(\frac{zt}{2}\right)^t}{\Gamma(t+1)}
  \sum_{m=0}^{+\infty}
  \frac{B_m^{(t+1)}\left(\frac{t}{2}\right)}{m!}
  (-t)_m
  \left(\frac{zt}{2}\right)^{-m}\,.
  \label{eq:disc-result-section}
\end{equation}
where $(a)_m=\Gamma(a+m)/\Gamma(a)$ is the Pochhammer symbol.
The second factor is the hypergeometric function, which is a series in
$1/z^2$,
\begin{equation}
  {}_2F_1\left(
    \frac{J+1}{2},
    \frac{J+2}{2},
    J+\frac{d-1}{2},
    \frac{1}{z^2}
  \right)
  =
  \sum_{n=0}^{+\infty}
  \frac{(J+1)_{2n}}
  {\left(J+\frac{d-1}{2}\right)_n 2^{2n}n!}\,
  z^{-2n}\,.
  \label{eq:hypergeom-expansion-section}
\end{equation}
Multiplying Eqs.~\eqref{eq:disc-result-section}
and~\eqref{eq:hypergeom-expansion-section}, and collecting the
coefficient of $z^{t-k}$, gives the convolution sum
\begin{equation}
\begin{aligned}
  \tilde\beta_k(J,t)
  =
  {\cal K}_d(J)
  \frac{\pi\left(\frac{t}{2}\right)^t}{\Gamma(t+1)}
  \sum_{n=0}^{\lfloor k/2\rfloor}
  &
  \frac{(J+1)_{2n}}
  {
  \left(J+\frac{d-1}{2}\right)_n
  2^{2n}n!
  }
  \\
  &\times
  \frac{
  B_{k-2n}^{(t+1)}\left(\frac{t}{2}\right)
  }
  {(k-2n)!}
  (-t)_{k-2n}
  \left(\frac{t}{2}\right)^{-(k-2n)}\,.
\end{aligned}
\label{eq:beta-tilde-section}
\end{equation}
The residue of the $k$-th daughter trajectory follows by setting
$J=t-k$, see Eq.~\eqref{eq:beta-from-betatilde}. The simplification
comes from the two Pochhammer symbols in the numerator, which at
$J=t-k$ combine into
\begin{equation}
  (t-k+1)_{2n}\,(-t)_{k-2n}
  =
  \frac{\Gamma(t-k+2n+1)}{\Gamma(t-k+1)}\,
  (-1)^{k}\frac{\Gamma(t+1)}{\Gamma(t-k+2n+1)}
  =
  (-1)^k\,\frac{\Gamma(t+1)}{\Gamma(t-k+1)}\,,
  \label{eq:pochhammer-product}
\end{equation}
independently of $n$. The factor $\Gamma(t+1)$ cancels the one in the
prefactor of Eq.~\eqref{eq:beta-tilde-section}, and $\Gamma(t-k+1)$
cancels against the numerator of ${\cal K}_d(t-k)$,
Eq.~\eqref{eq:Kd-def}. What remains of the Gamma functions is
$1/\big[\Gamma(t-k+\frac{d-1}{2})(t-k+\frac{d-1}{2})_n\big]
=1/\Gamma(t-k+\frac{d-1}{2}+n)$. Factoring out the leading
trajectory, $\Gamma(t+\frac{d-1}{2})/\Gamma(t-k+\frac{d-1}{2}+n)
=(t-k+\frac{d-1}{2}+n)_{k-n}$, which we split as
$(t-k+\frac{d-1}{2}+n)_{\lfloor k/2\rfloor-n}\,
(t-k+\frac{d-1}{2}+\lfloor k/2\rfloor)_{\lfloor (k+1)/2\rfloor}$ to
pull the $n$-independent part out of the sum. One finds
\begin{equation}
  \beta_k(t)
  =
  \beta_0(t)\,
  \frac{p_k(t)}{t^k}\,
  \Big(t-k+\tfrac{d-1}{2}+\big\lfloor\tfrac{k}{2}\big\rfloor\Big)_{\lfloor\frac{k+1}{2}\rfloor}\,,
  \label{eq:beta-final-section}
\end{equation}
where
\begin{equation}
  \beta_0(t)
  =
  \frac{
  \pi^{\frac{3-d}{2}}t^t
  }
  {
  2^{2t+2d-3}
  \Gamma\left(t+\frac{d-1}{2}\right)
  }\,,
  \label{eq:beta0-section}
\end{equation}
and
\begin{equation}
  \boxed{\,\,
    p_k(t)=(-1)^k\,2^{2k}\sum_{n=0}^{\lfloor k/2\rfloor}
    \frac{\big(t-k+\frac{d-1}{2}+n\big)_{\lfloor k/2\rfloor-n}}{2^{4n}\,n!\,(k-2n)!}\,
    t^{2n}\,B_{k-2n}^{(t+1)}\!\left(\frac{t}{2}\right)
  \,\,}
  \label{eq:pk-section}
\end{equation}
The first few polynomials $p_k$\footnote{The generalized
  Bernoulli polynomials already appear implicitly in the calculation
  of Drago and Matsuda~\cite{Drago:1969hx}, through the
  generating function in their Eq.~(8). See also footnote~18
  of~\cite{Sivers:1971ig}.} read, in the shifted variable $t+k$ which is
the one relevant for the couplings (see Eq.~\eqref{eq:cnJ-pk} below),
\begin{equation}
\begin{aligned}
  p_0(t)=&1\,,\\
  p_1(t+1)=&2\,,\\
  p_2(t+2)=&\frac{t^2}{3}+\frac{13-d}{3}\,t+4\,,\\
  p_3(t+3)=&\frac{2t^2}{3}+\frac{2(13-d)}{3}\,t+2(10-d)\,,\\
 p_4(t+4)=&\frac{t^4}{18}+\left(\frac{89}{45}-\frac{d}{9}\right)t^3
  +\left(\frac{d^2}{18}-\frac{106\,d}{45}+\frac{419}{18}\right)t^2\\
  &\qquad \qquad+\left(\frac{11\,d^2}{45}-\frac{32\,d}{3}+\frac{4309}{45}\right)t
  +\frac{32\,(11-d)}{3}\,,
\end{aligned}
\label{eq:pk-first}
\end{equation}
The degree of $p_k(t)$ is $\deg p_k(t)=2\lfloor k/2\rfloor$. This fact is
proven in Appendix~\ref{app:bernoulli} and arises from elementary
though lengthy manipulations of generalized Bernoulli polynomials.

\paragraph{Couplings and positivity.} Combining
Eq.~\eqref{eq:c-beta-relation} with Eq.~\eqref{eq:beta-final-section},
the coupling of the state of mass $m_n^2=n$ and spin $J=n-k$ on the
$k$-th daughter trajectory is
\begin{equation}
  c_{n,n-k}
  =
  n_{n-k}^{(d)}\,\beta_0(n)\,
  \frac{\left(n-k+\frac{d-1}{2}+\left\lfloor\frac{k}{2}\right\rfloor\right)_{\left\lfloor\frac{k+1}{2}\right\rfloor}}{n^k}\,
  p_k(n)\,,
  \qquad 0\le k\le n\,.
  \label{eq:cnJ-pk}
\end{equation}
For any fixed $k$ the polynomial is fixed and we know the couplings on
the whole trajectory.

We checked this formula in $d=4$ against the couplings computed
exactly by Legendre projection of the residue: the two agree as
rational numbers for all $n\le100$.
For $n\ge k\ge0$ and $n\ge1$, all the prefactors are manifestly
positive. Unitarity, $c_{n,J}\ge0$, is therefore equivalent to the
positivity of the shifted polynomials $p_k(J+k)$ at the non-negative
integers $J=0,1,2,\dots$, for every $k$. What was observed
in~\cite{Eckner:2024ggx} is much stronger: in dimensions $d<10$, the
shifted polynomials $p_k(t+k)$ appear to have only positive
coefficients (in $d=10$ only non-negative ones: the constant term of
$p_3(t+3)$ is $2(10-d)$). We checked this up to $k=200$ in
$d=4$.
In $d=3$ and $d=5,\dots,10$ we checked it for all $k\le100$; in $d=10$
the constant term of $p_3(t+3)$ is the only vanishing coefficient in
this range.  In~\cite{Eckner:2024ggx}, this property was dubbed
``super-unitarity''. We do not prove it in this paper.
The top coefficient of $p_k(t+k)$ is positive in every dimension, see
Eq.~\eqref{eq:pk-leading}, and the constant term is proportional to
the spin-zero coupling $c_{k,0}$. The signs of the intermediate
coefficients, which are sums of coefficients of generalized Bernoulli
polynomials, we do not control.

\subsection{Integral representation}
\label{sec:integral-rep}

We finish this section by giving an integral representation for the
sum in Eq.~\eqref{eq:pk-section}, which we use in
Sec.~\ref{sec:limit-curve} to study the residues at large $k$. We work
with the shifted polynomials $q_k(t)$ defined by
\begin{equation}
  q_k(t):=\frac{(-1)^k}{4^k}\,p_k(t+k)\,.
  \label{eq:qk-def}
\end{equation}
By Eq.~\eqref{eq:cnJ-pk}, $q_k(J)$ is proportional to the coupling
$c_{J+k,J}$ of spin $J$ at level $n=J+k$. The normalization cancels
the factor in front of the sum in Eq.~\eqref{eq:pk-section}, so that
\begin{equation}
  q_k(t)=\sum_{n=0}^{\lfloor k/2\rfloor}
  \frac{\big(t+\frac{d-1}{2}+n\big)_{\lfloor k/2\rfloor-n}}{2^{4n}\,n!\,(k-2n)!}\,
  (t+k)^{2n}\,B_{k-2n}^{(t+k+1)}\!\left(\frac{t+k}{2}\right).
  \label{eq:qk-sum}
\end{equation}

Using~\eqref{eq:gen-bernoulli-def}, the generalized Bernouilli
polynomials can be re-written in terms of their generating function
using Cauchy's theorem. Using further that
$\frac{y\,e^{y/2}}{e^y-1}=\frac{y/2}{\sinh(y/2)}$, and setting
$y=2\tau$, we then get:
\begin{equation}
  \frac{B_j^{(t+k+1)}\big(\frac{t+k}{2}\big)}{j!}
  =\oint\frac{d\tau}{2\pi i}\,\frac{1}{2^j\,\tau^{j+1}}\,
  \frac{2\tau}{e^{2\tau}-1}\left(\frac{\tau}{\sinh\tau}\right)^{t+k},
  \label{eq:bernoulli-cauchy}
\end{equation}
where the contour encircles $\tau=0$ counterclockwise inside the disk
$|\tau|<\pi$, and $(\tau/\sinh\tau)^{t+k}$ is defined by the branch
equal to $1$ at $\tau=0$. We then have
\begin{equation}
  q_k(t)=\oint\frac{d\tau}{2\pi i}\,\frac{1}{2^k\tau^{k+1}}\,
  \frac{2\tau}{e^{2\tau}-1}\left(\frac{\tau}{\sinh\tau}\right)^{t+k}
  \sum_{n=0}^{\lfloor k/2\rfloor}\frac{\big(t+\frac{d-1}{2}+n\big)_{\lfloor k/2\rfloor-n}}{n!}\left(\frac{(t+k)\,\tau}{2}\right)^{2n}\,,
\end{equation}
which can now be resummed easily. Let $b=t+\frac{d-1}{2}$.  Using
$(b+n)_{\lfloor k/2\rfloor-n}=\Gamma(b+\lfloor
k/2\rfloor)/\Gamma(b+n)$, the sum is $\Gamma(b+\lfloor k/2\rfloor)$
times the truncation of the series
\begin{equation}
  \sum_{n=0}^{\infty}\frac{x^n}{n!\,\Gamma(b+n)}=\frac{{}_0F_1(b;x)}{\Gamma(b)}\,,
  \label{eq:0F1-def}
\end{equation}
where ${}_0F_1(b;x)=\sum_{n\ge0}\frac{x^n}{(b)_n\,n!}$ is the
confluent hypergeometric limit function.\footnote{
  \texttt{Hypergeometric0F1[b,x]} in Mathematica, denoted
  ${}_0F_1(-;b;x)$ in DLMF~\cite[\S16.2]{DLMF}. At $b=0,-1,-2,\dots$,
  the right-hand side of Eq.~\eqref{eq:0F1-def} is understood as its
  limit.}  In the integral, the truncation can be dropped: a term with
$n>\lfloor k/2\rfloor$ comes with $\tau^{2n}$, $2n>k$, so that its
integrand is analytic at the origin and its integral
vanishes. Therefore we end up with
\begin{equation}
  q_k(t)=\frac{\Gamma\big(t+\frac{d-1}{2}+\lfloor\frac k2\rfloor\big)}{2^k\,\Gamma\big(t+\frac{d-1}{2}\big)}
  \oint\frac{d\tau}{2\pi i}\,\frac{1}{\tau^{k+1}}\,
  \frac{2\tau}{e^{2\tau}-1}\left(\frac{\tau}{\sinh\tau}\right)^{t+k}
  {}_0F_1\!\left(t+\tfrac{d-1}{2};\left(\tfrac{(t+k)\,\tau}{2}\right)^2\right).
  \label{eq:qk-bessel}
\end{equation}
The dependence on $k$ now sits in the exponents $\tau^{-k-1}$ and
$(\tau/\sinh\tau)^{t+k}$ and in the argument of the ${}_0F_1$, which
is what makes a large-$k$ analysis possible.

\section{Large-order asymptotics: couplings and limit curve of the zeros}
\label{sec:limit-curve}

In this section we study $q_k(t)$ at large $k$, with $t/k$ fixed. In
Sec.~\ref{sec:exact-rep} we derive the saddle-point equations that
govern this limit. In Sec.~\ref{sec:couplings} we bound the
exponential growth of the couplings $c_{n,J}$ from unitarity, and show
that the real saddle at positive $t$ gives the same rate. In
Sec.~\ref{sec:veneziano-curve} we turn to complex $t$ and to the zeros
of $q_k(t)$.

\subsection{Saddle points at large $k$}
\label{sec:exact-rep}

We take $k\to\infty$ in Eq.~\eqref{eq:qk-bessel} with
\begin{equation}
  \label{eq:sigma-def}
 \sigma=t/k
\end{equation}
fixed.
At large $k$, the $k$ dependent terms are $1/\tau^k=e^{-k\log\tau}$
and
$(\tau/\sinh\tau)^{t+k}=e^{k(1+\sigma)\log\left(\frac{\tau}{\sinh\tau}\right)}$,
while $2\tau/(e^{2\tau}-1)$ does not depend on $k$. We should first
extract the high $k$ limit of the ${}_0F_1$ function. We use that the
${}_0F_1$ is a modified Bessel function,
${}_0F_1(b;x)=\Gamma(b)\,x^{(1-b)/2}I_{b-1}(2\sqrt x)$, here of large
order $b-1\simeq k\sigma$ and large argument
$2\sqrt x=k(1+\sigma)\tau$; the shift by $\frac{d-1}{2}$ in $b$ does
not depend on $k$, so that $d$ drops out at leading order. In this
regime the ${}_0F_1$ is a sum of two exponentials\footnote{This is the
  standard WKB asymptotics of Bessel functions of large
  order~\cite{Olver:1974,Bender:1999box}. With $\nu=k\sigma$ and
  $z=(1+\sigma)\tau/\sigma$, one has
  $K_\nu(\nu z)\sim(\pi/2\nu)^{1/2}(1+z^2)^{-1/4}e^{-\nu\xi(z)}$, with
  $\xi(z)=\sqrt{1+z^2}+\log\frac{z}{1+\sqrt{1+z^2}}$~\cite[Eq.~10.41.4]{DLMF},
  and
  $I_\nu(z)=\frac{i}{\pi}\big[K_\nu(ze^{i\pi})-e^{-i\pi\nu}K_\nu(z)\big]$~\cite[Eq.~10.34.2]{DLMF},
  which gives the two exponentials $e^{\pm\nu\xi(z)}$.}
\begin{equation}
  {}_0F_1\!\left(k\sigma;\tfrac{k^2(1+\sigma)^2\tau^2}{4}\right)
  \simeq\sum_{\eta=\pm1}A_\eta(\tau)\,
  e^{k\left[\eta S(\tau)-\sigma\log\left(\frac{\sigma+\eta S(\tau)}{2}\right)\right]}\,,
  \qquad
  S(\tau)=\sqrt{\sigma^2+(1+\sigma)^2\tau^2}\,,
  \label{eq:m-saddle}
\end{equation}
where we have omitted a factor independent of $\tau$, collected in the
prefactor of Eq.~\eqref{eq:saddle-sum} below. The coefficients
$A_\eta(\tau)$ are not exponential in $k$, and in some regions of the $\tau$
plane one of them vanishes. Eq.~\eqref{eq:m-saddle} holds away from
the two points where $S(\tau)=0$.
These formulas are stated in~\cite{DLMF} for $\nu\to+\infty$; we use
Eq.~\eqref{eq:m-saddle} for complex $\sigma$, where we checked it
numerically.
Inserting Eq.~\eqref{eq:m-saddle} in
  Eq.~\eqref{eq:qk-bessel}, the integrand of $q_k(t)$ becomes a sum of
  two exponentials $e^{k\Phi_\eta(\tau)}$, $\eta=\pm1$, where
\begin{equation}
  \Phi_\eta(\tau)=-\log\tau+(1+\sigma)\log\left(\frac{\tau}{\sinh\tau}\right)+\eta S(\tau)-\sigma\log\left(\frac{\sigma+\eta S(\tau)}{2}\right)\,.
  \label{eq:action}
\end{equation}
Its saddle points are those of $\Phi_+(\tau)$ and of
  $\Phi_-(\tau)$. We denote them by $\tau_j$, with $\eta_j$ the
  corresponding sign, and the saddle-point method gives
\begin{equation}
  q_k(k\sigma)\approx k^{k/2}\,e^{k\left[\left(\sigma+\frac12\right)\log\left(\sigma+\frac12\right)-\sigma-\frac12-\log2\right]}
  \sum_j C_j\,e^{k\Phi_{\eta_j}(\tau_j)}\,,
  \label{eq:saddle-sum}
\end{equation}
where the prefactor collects the $\Gamma$ functions and $2^{-k}$ of
Eq.~\eqref{eq:qk-bessel} and the $\tau$-independent factors of
Eq.~\eqref{eq:m-saddle}. The coefficients $C_j$ are not exponential in
$k$, and they can vanish: not all saddles contribute in
general. Determining which do can in theory be done via computing
intersection number between steepest descent contours and our original
Cauchy contour, but this lies beyond the scope of the paper.

Let us now find the saddles. Differentiating Eq.~\eqref{eq:action},
with $S'(\tau)=(1+\sigma)^2\tau/S(\tau)$, gives
\begin{equation}
  \Phi_\eta'(\tau)
  =
  \frac{\sigma}{\tau}-(1+\sigma)\coth\tau
  +\frac{(1+\sigma)^2\tau}{\sigma+\eta S(\tau)}
  =
  \frac{\eta S(\tau)-(1+\sigma)\tau\coth\tau}{\tau}\,,
  \label{eq:action-derivative}
\end{equation}
where we used $(1+\sigma)^2\tau^2=S(\tau)^2-\sigma^2$ and $\eta^2=1$. The saddle
points $\Phi_\eta'(\tau_*)=0$ therefore satisfy
$\eta S(\tau_*)=(1+\sigma)\tau_*\coth\tau_*$. Squaring, and using
$\sigma\neq0$, gives
\begin{equation}
  \frac{\sinh\tau_*}{\tau_*}=\pm\frac{\sigma+1}{\sigma}\,.
  \label{eq:master}
\end{equation}
A solution with sign $\pm$ has $\eta S(\tau_*)=\pm\sigma\cosh\tau_*$;
we call these the $\pm$ families. Each family has infinitely many
solutions, which we label by the strips
$\ell\pi<|\mathrm{Im}\,\tau|<(\ell+1)\pi$. In theory, they come in
pairs $\tau_*$, $-\tau_*$, whose actions have the same real part ($S(\tau)$
and $\tau/\sinh\tau$ are even, and $-\log\tau$ changes by $\pm i\pi$);
but since we only compare growth rates, we count each pair
once. The solutions are shown in the $\tau$ plane in
Figs.~\ref{fig:tau-plane} and~\ref{fig:appendix-saddles} of
App.~\ref{app:saddle-selection}.

These saddles will be useful in the two subsections below.

\subsection{Growth of the couplings}
\label{sec:couplings}
We first turn to the exponential growth of the physical couplings
$c_{n,J}$ at large $n$ and $J$, with $J/n\to x$ and $x\in(0,1)$
fixed. We initially studied that with the saddle, but Claude Opus~5.5
found a simple bound using only unitarity, which we present first.

\begin{figure}[t]
  \centering
  \includegraphics[width=0.8\linewidth]{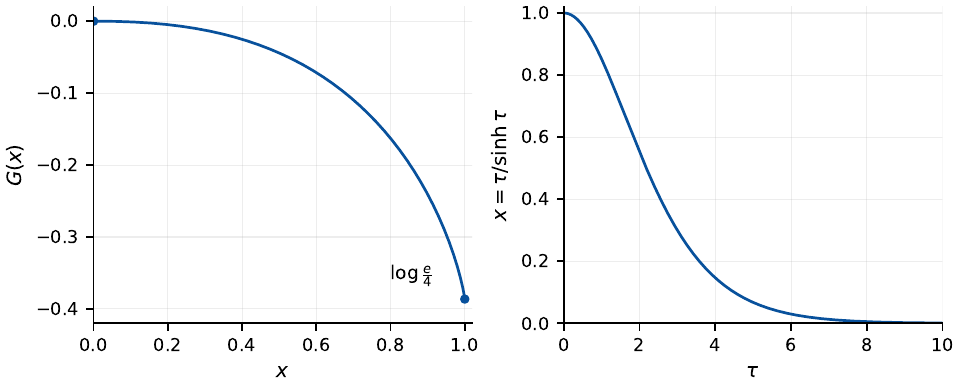}
  \caption{Left: the growth rate $G(x)$ of the couplings,
    Eq.~\eqref{eq:G-param}, which goes from $G(0)=0$ to
    $G(1)=\log(e/4)$. Right: the relation Eq.~\eqref{eq:x-tau}
    between $x$ and $\tau$.}
  \label{fig:G}
\end{figure}

Fix the level $n$ and take $z>1$. With $s=\frac n2(z-1)$, the
decomposition Eq.~\eqref{eq:vene-cnJ} of the residue (with $s$ in
place of $t$) reads
\begin{equation}
  R_n(z):=\frac{(s+1)_n}{n!}=\sum_{J'=0}^{n}c_{n,J'}\,P_{J'}^{(d)}(z)\,.
  \label{eq:Rn}
\end{equation}
For $d\le10$ all the $c_{n,J'}$ are non-negative, as a consequence of
the no-ghost theorem, and as also recently proven directly
in~\cite{Mansfield:2025gca} (and for $d\le6$
in~\cite{Arkani-Hamed:2022gsa}). In addition, for $z>1$ all the
$P_{J'}^{(d)}(z)$ are positive. The sum is then larger than any one of
its terms, so that for every $J$ and every $z>1$
\begin{equation}
  c_{n,J}\le\frac{R_n(z)}{P_J^{(d)}(z)}\,.
  \label{eq:cnJ-bound}
\end{equation}
At large $n$ with $z$ fixed, Stirling's formula gives
$\frac1n\log R_n(z)\to f(z)$, with
\begin{equation}
  f(z)=\frac{z+1}{2}\log\frac{z+1}{2}-\frac{z-1}{2}\log\frac{z-1}{2}\,,
  \label{eq:f-GM}
\end{equation}
the tree-level fixed-angle exponent of~\cite{Gross:1987kza}, evaluated
on the pole and at positive $s$ (cf.\ also App.~D
of~\cite{Caron-Huot:2016icg}). Besides, $P_J^{(d)}(z)=e^{J\,\mathrm{arccosh}\,z}$
up to factors not exponential in $J$. Taking any sequence of spins with $J/n\to x$ and minimizing
Eq.~\eqref{eq:cnJ-bound} over $z$ gives
$c_{n,J}\le e^{n\,G(x)}$, up to factors not exponential in
  $n$, where
\begin{equation}
  G(x)=\min_{z>1}\Big[f(z)-x\,\mathrm{arccosh}\,z\Big]\,.
  \label{eq:G-couplings}
\end{equation}
 The function $G(x)$ is
shown in Fig.~\ref{fig:G} and this function does not depend on $d$.
The minimum can be computed explicitly. For each $x\in(0,1)$,
  let $\tau>0$ be the unique solution of
\begin{equation}
  x=\frac{\tau}{\sinh\tau}\,,
  \label{eq:x-tau}
\end{equation}
which exists since $\tau/\sinh\tau$ decreases from $1$ to $0$
  as $\tau$ goes from $0$ to $\infty$. This defines $\tau$ as a
  function of $x$. The minimum in Eq.~\eqref{eq:G-couplings} is
  reached at the single point\footnote{With $u=\mathrm{arccosh}\,z$,
  the derivative of $f(\cosh u)$ is
  $\frac12\sinh u\log\frac{z+1}{z-1}$. Writing $z=\coth\tau$, it
  equals $\tau/\sinh\tau$, which increases from $0$ to $1$ as $u$
  increases from $0$ to $\infty$.}
\begin{equation}
  z=\coth\tau\,,
  \label{eq:z-min}
\end{equation}
and its value is
\begin{equation}
  G(x)=\tau\coth\tau-\log(2\sinh\tau)-x\,\log\coth\frac\tau2\,,
  \label{eq:G-param}
\end{equation}
where $\tau$ is the function of $x$ defined by
  Eq.~\eqref{eq:x-tau}, and where we used
  $f(\coth\tau)=\tau\coth\tau-\log(2\sinh\tau)$ and
  $\mathrm{arccosh}(\coth\tau)=\log\coth\frac\tau2$.
Eq.~\eqref{eq:x-tau} cannot be inverted in closed form, so that
  $G(x)$ is not an elementary function of $x$. As $x$ goes from $0$ to
  $1$, $\tau$ goes from $\infty$ to $0$ (right panel of
  Fig.~\ref{fig:G}).

Note that the bound cannot be improved: for each $x\in(0,1)$ there is
a sequence of spins with $J/n\to x$ whose couplings grow at the rate
$G(x)$. Indeed, fix $z>1$ and let $J_n$ be the spin of the
  largest of the $n+1$ terms of Eq.~\eqref{eq:Rn}. This term is at
  least their average,
  $c_{n,J_n}P_{J_n}^{(d)}(z)\ge R_n(z)/(n+1)$. Dividing by
  $P_{J_n}^{(d)}(z)$, and since $1/(n+1)$ is not exponential in $n$,
  the coupling $c_{n,J_n}$ grows at least at the rate
  $f(z)-x'\,\mathrm{arccosh}\,z$, where $x'$ is the limit of $J_n/n$
  (along a subsequence if needed). By the bound, this rate is at most
$G(x')$, which is itself at most $f(z)-x'\,\mathrm{arccosh}\,z$ by
Eq.~\eqref{eq:G-couplings}. The three are thus equal, and $z$ is the
minimizer for $x'$: $x'$ and $z$ are related by
  Eqs.~\eqref{eq:x-tau} and~\eqref{eq:z-min}.
This does not tell us how $c_{n,J}$ grows at a given spin, which is
what we are after; for this we use the saddle point below.
At the endpoints, $G(x)\to0$ as $x\to0$, consistent with the
non-exponential behaviour at fixed spin~\cite{Arkani-Hamed:2022gsa},
and $G(1)=\log(e/4)$, the exponential decay rate along the leading
Regge trajectory.
More precisely, for $x\to0$ we find, at leading logarithmic
  order,
\begin{equation}
  G(x)\simeq-\frac{x^2}{2\log(1/x)}\,.
  \label{eq:G-small-x}
\end{equation}
For comparison, Eq.~(4.23) of~\cite{Caron-Huot:2016icg}
gives $\log c_{n,J}\simeq-J^2/(2n\log n)$ in a different limit.
Our estimate at fixed $x$ gives no uniform control as $J/n\to0$.

\begin{figure}[h!]
  \centering
  \includegraphics[width=0.6\linewidth]{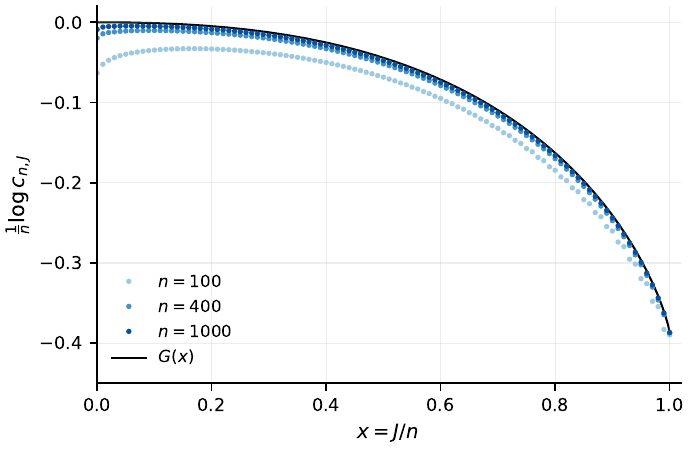}
  \caption{$\frac1n\log c_{n,J}$ as a function of $x=J/n$ at
    $n=100,400,1000$, $d=4$ (exact values, every $n/100$-th spin),
    compared with $G(x)$ of Eq.~\eqref{eq:G-param}.}
  \label{fig:couplings-rate}
\end{figure}

\paragraph{Saddle point of the integral representation.}
The same function is obtained from the saddle points of
Sec.~\ref{sec:exact-rep}. By Eq.~\eqref{eq:cnJ-pk}, $c_{n,J}$ is
proportional to $q_k(t)$ at $t=J$, $k=n-J$, i.e.\ at
$\sigma=t/k=x/(1-x)>0$. There Eq.~\eqref{eq:master} with the $+$ sign
has a single real positive solution, since $\sinh\tau/\tau$ increases
from $1$ to $\infty$ on $\tau>0$,
\begin{equation}
  \frac{\sinh\tau}{\tau}=\frac{n}{J}\,,
  \label{eq:tau-couplings}
\end{equation}
This is Eq.~\eqref{eq:x-tau}, with $x=J/n$. Assuming that
this saddle dominates Eq.~\eqref{eq:saddle-sum}, and including the
trivial large-$n$ expansion of the prefactors of
Eq.~\eqref{eq:cnJ-pk}, we get
\begin{equation}
  \frac1n\log c_{n,J}\to x\Big(\cosh\tau-2\log\big(2\cosh\tfrac\tau2\big)\Big)-(1-x)\log(2\sinh\tau)\,,
  \label{eq:G-tau}
\end{equation}
which is $G(x)$ of Eq.~\eqref{eq:G-param} (use
$x\cosh\tau=\tau\coth\tau$ and
$\sinh\tau/(2\cosh^2\frac\tau2)=\tanh\frac\tau2$). The unitarity bound is therefore saturated at every spin if this
saddle dominates, which the exact couplings support, see
Fig.~\ref{fig:couplings-rate}.
The saddle $\tau_+$ which dominates outside the limit curve in
Sec.~\ref{sec:veneziano-curve} is the continuation of this saddle to
complex $\sigma$: following the real solution of
Eq.~\eqref{eq:tau-couplings} numerically from $\sigma=1$, through the
upper half-plane and outside the curve, we arrive at the values of
$\tau_+$ of Tab.~\ref{tab:saddles} (up to $\tau\to-\tau$).

\subsection{The Veneziano limit curve}
\label{sec:veneziano-curve}

We now leave the positive real axis and study $q_k(t)$ at complex
$\sigma$, where it has zeros.

\subsubsection{The truncated exponential and the Szeg\H{o} curve}
Let us first explain how limit curves come about in families of
polynomials. The simplest example is the Szeg\H{o} curve~\cite{Szego:1924},
coming from the zeros of the polynomials which build up the Taylor
expansion of the exponential function. Define
\begin{equation}
  \label{eq:trunc-exp}
    e_N(z) = \sum_{n=0}^N \frac{z^n}{n!}
\end{equation}
For finite $N$, the function has zeros at some location in the complex
plane. However, at the limit $N=\infty$, the function reduces to the
exponential which does not vanish anywhere, hence the zeros must be
pushed away to infinity. A suitable rescaling makes them accumulate on
a \textit{limit curve}. How does this phenomenon arise?

As the degree $N$ increases, the exponential becomes large, and a zero
in Eq.~\eqref{eq:trunc-exp} can only come from several large terms
cancelling each other. Writing the sum as an integral over $n$, these
large terms are given by a saddle point and an endpoint. In this
example they are trivial to estimate.

Let us see where the saddles come from. Set $n=Nx$ and $z=N\zeta$. The
Stirling approximation gives $z^n/n!\approx e^{N\phi(x)}$ with
$\phi(x)=x(\log \zeta-\log x+1)$. The bulk of the sum is dominated by the
saddle $\phi'(x)=0$, i.e.\ $x=\zeta$, with $\phi(\zeta)=\zeta$. This simply
reproduces $e^{z}=e^{N\zeta}$. The truncation at $n=N$ adds a second,
endpoint contribution $e^{N\phi(1)}=e^{N(\log \zeta+1)}$. For $|\zeta|$ small
the bulk saddle dominates and $e_N\approx e^z$ has no zeros. Zeros
appear where the two contributions have equal modulus,
\begin{equation}
  \mathrm{Re}\,\zeta=\mathrm{Re}\,(\log \zeta+1)\quad\Longleftrightarrow\quad |\zeta\,e^{1-\zeta}|=1\,,\qquad |\zeta|\le1\,,
\end{equation}
which is the Szegő curve. The Veneziano curve Eq.~\eqref{eq:curve} arises
in the same way, except that both competing contributions are
saddles.

\begin{figure}[t]
  \centering \includegraphics[width=0.5\linewidth]{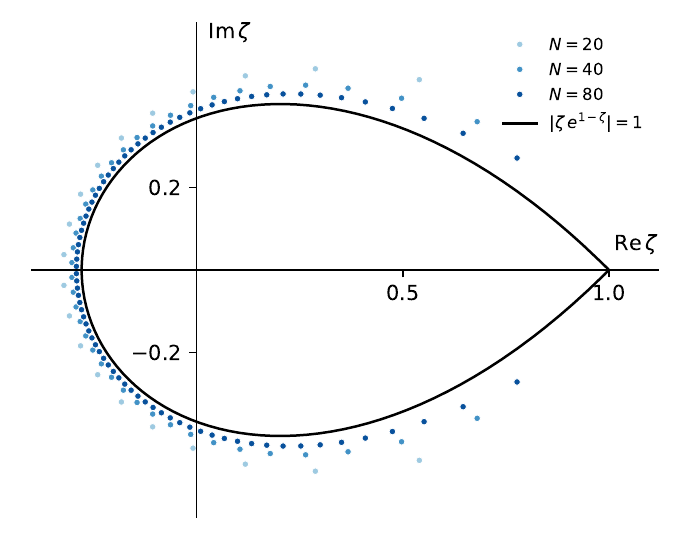}
  \caption{Zeros of the rescaled truncated exponential $e_N(N\zeta)$ for $N=20,40,80$, and the Szeg\H{o} curve $|\zeta\,e^{1-\zeta}|=1$, $|\zeta|\le1$.}
  \label{fig:szego}
\end{figure}

The zeros and the curve are shown in Fig.~\ref{fig:szego}.

\subsubsection{The zeros of $q_k(t)$}
\label{sec:venez-limit-curve}

\begin{figure}[t]
  \centering \includegraphics[width=0.7\linewidth]{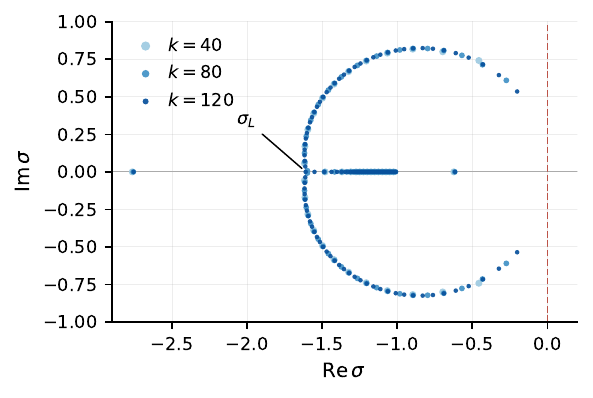}
  \caption{Rescaled zeros $\sigma=t/k$ of the shifted polynomial
    $q_k(t)$ for $k=40,80,120$ in $d=4$. All zeros lie at
    $\mathrm{Re}\,\sigma<0$ (dashed line: $\sigma=0$).}
  \label{fig:zeros}
\end{figure}

We now turn to the zeros of the shifted polynomials $q_k(t)$. 
Fig.~\ref{fig:zeros} shows them for $k=40$, $80$ and $120$ in $d=4$,
after rescaling $\sigma=t/k$. As $k$ grows, the rescaled zeros settle
on a fixed pattern. Most of them accumulate on a closed curve through
the origin, which crosses the negative real axis at
$\sigma_L\simeq-1.6085$. We also observe a segment of real zeros
on $[\sigma_L,-1]$, some of them close to the integers
$t+k=-1,-2,\dots$, and two isolated zeros near $\sigma=-2.75$
and $\sigma=-0.61$.

\subsubsection{The limit curve}
\label{sec:curve-saddles}
By Eq.~\eqref{eq:saddle-sum}, $|q_k(t)|$ is governed at large $k$ by the
contributing saddle with the largest $\mathrm{Re}\,\Phi_\eta(\tau)$. Where a
single saddle dominates, $q_k(t)$ cannot vanish. Zeros can only appear
where two contributions have equal modulus and cancel each other, as
in the Szeg\H{o} example. We could not derive which saddles contribute. We identified them
numerically, by comparing their actions with the exact $|q_k(t)|$ at
$k=140$ (App.~\ref{app:saddle-selection}).
Two saddles suffice, $\tau_+$ outside the curve and $\tau_-$ inside
it. This gives a candidate limiting locus for the complex
zeros, where the actions $\Phi_\pm(\sigma)$ have equal real part,
\begin{equation}
  \mathcal C=\{\sigma\in\mathbb C:\ \mathrm{Re}\,\Phi_+(\sigma)=\mathrm{Re}\,\Phi_-(\sigma)\}\,,
  \label{eq:curve}
\end{equation}
At $k=140$, all 88 complex zeros lie within $0.025$ of this curve
(Fig.~\ref{fig:limit-curve}). Since $d$ dropped out of $\Phi_\pm(\sigma)$, the
curve does not depend on $d$ at leading order.

We came across this limit curve while studying the unitarity of the
Veneziano amplitude.

\section{Virasoro-Shapiro and Matsuda amplitudes}
\label{sec:other-amplitudes}

In this section we ask which features of the Veneziano residues
persist for two other dual-model amplitudes: the Virasoro--Shapiro
amplitude~\cite{Virasoro:1969me,Shapiro:1970gy}, and the Matsuda
deformation of the Veneziano
amplitude~\cite{Matsuda:1969cso,Haring:2023zwu}.\footnote{We thank Yu-tin
  Huang for a discussion on this topic.}
See also~\cite{Komatsu:2025onf} for a worldsheet description of
  related deformations of the Veneziano amplitude.
We apply the method of
Sec.~\ref{sec:residues} to obtain their residues, compare the results
with exact Gegenbauer projections, and look at the zeros of the
residue polynomials. The details are in
Appendix~\ref{app:other-amplitudes}.

\paragraph{Virasoro--Shapiro amplitude.}
The Regge residues of a closely related Virasoro amplitude
were studied in four dimensions by Kawai~\cite{Kawai:1971Regge}.
We keep massless external scalars ($m^2=0$, $s+t+u=0$) and set the
closed-string slope to $\alpha'=4$, so that the massive poles lie at
$m_n^2=n\in\mathbb N_{\ge1}$. The amplitude reads
\begin{equation}
  A_{\mathrm{VS}}(s,t)
  =
  -\frac{\Gamma(-s)\Gamma(-t)\Gamma(-u)}
  {\Gamma(1+s)\Gamma(1+t)\Gamma(1+u)}\,,
  \qquad s+t+u=0\,.
  \label{eq:vs-ampl}
\end{equation}
where the overall sign makes the residues at the massive poles
positive. This is the form which arises in superstring theory, with a
massless pole $1/(stu)$. Contrary to what we did for the Veneziano
amplitude, we keep the $+1$ in the arguments of the denominator: the
residues at the massive poles are then perfect squares, see
Eq.~\eqref{eq:vs-residue} below. Near $s=n\ge1$, using the reflection formula as in
Sec.~\ref{sec:Gen-Bernoulli},
\begin{equation}
  A_{\mathrm{VS}}(s,t)
  \underset{s\to n}{\sim}
  \frac{1}{n-s}\left(\frac{(t+1)_{n-1}}{n!}\right)^2\,,
  \qquad n=1,2,3,\dots
  \label{eq:vs-residue}
\end{equation}
The massless pole at $n=0$, $1/(stu)$, does not affect the large-$z$
tail of the Froissart--Gribov integral.

One subtlety compared to the Regge analysis of the Veneziano amplitude
is that the Virasoro one has $u$-channel poles. This implies that the
Froissart-Gribov projection is not unique anymore and we have to
introduce signature factors~\cite{Collins:1977jy}.
Let us review briefly this procedure. Firstly, since
$P_J^{(d)}(-z)=(-1)^JP_J^{(d)}(z)$ for integer $J$, the odd-spin
partial waves vanish and only even spins are exchanged. In the
Froissart--Gribov formula, the contour now wraps both the $s$-channel
cut on $[1,\infty)$ and the $u$-channel cut on $(-\infty,-1]$. The
change of variable $z\to-z$ on the left cut gives a factor
$(-1)^J$. Continuing $(-1)^J\to+1$ defines the even-signature partial
wave, which gives a factor of 2 in Eq.~\eqref{eq:FG-condensed} (cf.\
eq.~(2.49) of~\cite{Correia:2020xtr}):
\begin{equation}
  f_J^{(+)}(t)
  =
  2\,{\cal K}_d(J)
  \int_{1}^{+\infty}\frac{dz}{z^{J+1}}\,
  {}_2F_1\!\left(\frac{J+1}{2},\frac{J+2}{2},J+\frac{d-1}{2},\frac{1}{z^2}\right)
  \Disc_s A_{\mathrm{VS}}(s(z),t)\,.
  \label{eq:FG-vs}
\end{equation}
In the Sommerfeld--Watson representation, $P_{\alpha_k}^{(d)}(-z)$ in
Eq.~\eqref{eq:regge-expansion} is replaced accordingly by
$\frac12\big(P_{\alpha_k}^{(d)}(-z)+P_{\alpha_k}^{(d)}(z)\big)$~\cite{Collins:1977jy}.
The smooth function that interpolates the residues is
\begin{equation}
  \label{eq:DVS}
  D_{\mathrm{VS}}(s,t)=\pi\,\Gamma(s+t)^2/(\Gamma(s+1)^2\Gamma(t+1)^2)\,.
\end{equation}
Its large-$z$ expansion starts at $z^{2t-2}$ and proceeds in powers of
$z^{-2}$ (Appendix~\ref{app:other-amplitudes}), so the trajectories
are
\begin{equation}
  \alpha_k^{\mathrm{VS}}(t)=2t-2-k\,,
  \qquad k=0,2,4,\dots
  \label{eq:vs-trajectories}
\end{equation}
and the residues of odd $k$ vanish (also seen in
App.~\ref{app:other-amplitudes}, from the parity of $B_j^{(t)}(t/2)$).
For even $k$, the trajectory has slope $2$. It passes through the even
spins $J=2n-2-k$ at integer $t=n$, and through odd spins at
half-integer $t$, where the even-signature combination vanishes, so
that no wrong-signature poles appear. Matching the pole at $t=n$ as in
Sec.~\ref{sec:method}, now with
$\sin\pi\alpha_k^{\mathrm{VS}}(t)\simeq 2\pi(t-n)$, gives
\begin{equation}
  c_{n,2n-2-k}
  =
  \frac{1}{2}\,n_{2n-2-k}^{(d)}\,\beta_k^{(+)}(n)\,,
  \qquad n\ge1\,,\quad k\in2\mathbb N\,,\quad 0\le k\le 2n-2\,.
  \label{eq:c-beta-vs}
\end{equation}
The factor $\frac12$ from the slope compensates the factor $2$ from the
two cuts in Eq.~\eqref{eq:FG-vs}.
Expanding Eq.~\eqref{eq:FG-vs} at large $z$ as in
Sec.~\ref{sec:Gen-Bernoulli} (derivation in
App.~\ref{app:other-amplitudes}) gives, for even $k$,
\begin{equation}
  \beta_k^{(+)}(t)
  =
  \beta_0^{(+)}(t)\,
  \frac{\left(2t-2-\tfrac{k}{2}+\tfrac{d-1}{2}\right)_{\frac{k}{2}}}{(2t-1-k)_k}
  \left(\frac t2\right)^{-k}p_k^{\mathrm{VS}}(t)\,,
  \label{eq:beta-vs}
\end{equation}
where
\begin{equation}
  \beta_0^{(+)}(t)
  =
  \frac{2\,\pi^{\frac{3-d}{2}}}
  {2^{2t+2d-5}\,\Gamma\left(2t-2+\frac{d-1}{2}\right)}\,
  \frac{\Gamma(2t-1)}{\Gamma(t+1)^2}
  \left(\frac t2\right)^{2t-2}\,,
  \label{eq:beta0-vs}
\end{equation}
and $p_k^{\mathrm{VS}}(t)$ is a polynomial, with
$p_0^{\mathrm{VS}}(t)=1$.
It can be computed in a way similar to the polynomial $p_k(t)$ of the
Veneziano amplitude; we defer its explicit form,
Eq.~\eqref{eq:Pvs-def}, and a quick derivation to
App.~\ref{app:other-amplitudes}.
For even $k\ge2$ it has trivial zeros at $t=0,1,\dots,k/2$, which
we remove by defining
\begin{equation}
  p_k^{\mathrm{VS}}(t)
  =
  t(t-1)\cdots\left(t-\tfrac{k}{2}\right)\hat p_k^{\mathrm{VS}}(t)\,,
  \qquad k\ge2\text{ even}\,,
  \label{eq:Phat-vs}
\end{equation}
The first two non-trivial stripped polynomials read, in the shifted
variable $\frac{t+k+2}{2}$, which is the one relevant for the couplings
(by Eq.~\eqref{eq:c-beta-vs}, the coupling of spin $J$ involves
$\beta_k^{(+)}(n)$ at $n=\frac{J+k+2}{2}$),
\begin{equation}
\begin{aligned}
  \hat p_2^{\mathrm{VS}}\!\left(\tfrac{t+4}{2}\right)
  &=
  \frac{t^2}{12}+\frac{16-d}{12}\,t+1\,,\\
  \hat p_4^{\mathrm{VS}}\!\left(\tfrac{t+6}{2}\right)
  &=
  \frac{t^5}{576}+\frac{114-5d}{1440}\,t^4
  +\frac{5d^2-282d+3644}{2880}\,t^3\\
  &\quad
  +\frac{21d^2-958d+10944}{1440}\,t^2
  +\frac{19d^2-870d+11276}{720}\,t
  +\frac{d^2-18d+224}{24}\,.
\end{aligned}
\label{eq:Pvs-first}
\end{equation}

\paragraph{Matsuda amplitude.}
The Matsuda amplitude~\cite{Matsuda:1969cso}, in the one-parameter form
of~\cite[Table~1]{Haring:2023zwu}, depends on a dimensionless
parameter $\lambda$. In units $\alpha'=1$ with $m^2=0$ it reads
\begin{equation}
  A_{\mathrm{M}}(s,t;\lambda)
  =
  B(-s,-t)\,{}_2F_1\!\left(-s,-t;\frac{1-s-t}{2};\lambda\right)\,,
  \qquad B(-s,-t)=\frac{\Gamma(-s)\Gamma(-t)}{\Gamma(-s-t)}\,.
  \label{eq:ms-ampl}
\end{equation}
At $\lambda=0$ it reduces to the Veneziano amplitude. It has no
$u$-channel poles and is symmetric under $s\leftrightarrow t$. At
$s=n$, the hypergeometric series terminates, and each pole of its
denominator $(\frac{1-n-t}{2})_j$, $j\le n$, cancels against a zero of
$(t+1)_n(-t)_j$. The residue is therefore a polynomial in $t$:
\begin{equation}
  A_{\mathrm{M}}(s,t;\lambda)
  \underset{s\to n}{\sim}
  \frac{R_n^{\mathrm{M}}(t;\lambda)}{n-s}\,,
  \qquad
  R_n^{\mathrm{M}}(t;\lambda)
  =
  \frac{(t+1)_n}{n!}\,{}_2F_1\!\left(-n,-t;\frac{1-n-t}{2};\lambda\right).
  \label{eq:ms-residue}
\end{equation}
In $d=4$ the numerical tests of~\cite{Haring:2023zwu} support
unitarity for $0\le\lambda\le\frac12$, see also the discussion
of~\cite{Komatsu:2025onf}.
Since there is no $u$-channel cut, Eq.~\eqref{eq:FG-condensed} applies
unchanged. For $0\le\lambda<\frac12$ we find
$\alpha_k^{\mathrm{M}}(t)=t-k$ and
$c_{n,n-k}=n_{n-k}^{(d)}\beta_k^{\mathrm{M}}(n;\lambda)$.  Our
proposed formula for the residue has the same form as
Eq.~\eqref{eq:beta-final-section},
\begin{equation}
  \beta_k^{\mathrm{M}}(t;\lambda)
  =
  (1-2\lambda)^t\,\beta_0(t)\,
  \frac{2^k\, p_k^{\mathrm{M}}(t;\lambda)}{t^k(t-k+1)_k }\,
  \Big(t-k+\frac{d-1}2+\big\lfloor\tfrac{k}{2}\big\rfloor\Big)_{\lfloor\frac{k+1}{2}\rfloor}\,,
  \label{eq:beta-ms}
\end{equation}
where $p_k^{\mathrm{M}}(t;\lambda)$ is a polynomial in $t$,
with $p_0^{\mathrm{M}}(t;\lambda)=1$.
It can be computed in a way similar to the polynomial $p_k(t)$ of the
Veneziano amplitude, to which it reduces at $\lambda=0$:
$2^k\hat p_k^{\mathrm{M}}(t;0)=p_k(t)$, where
$\hat p_k^{\mathrm{M}}(t;\lambda)=p_k^{\mathrm{M}}(t;\lambda)/(t-k+1)_k$.
We defer its definition and a derivation to
App.~\ref{app:other-amplitudes}.

\paragraph{Exact check.}
We compared both formulas with an independent computation, in exact
rational arithmetic, in the ancillary Mathematica file
\texttt{other\_\allowbreak amplitudes\_\allowbreak residues.wl}. At each
level $n$, the pole residue, Eq.~\eqref{eq:vs-residue} or
Eq.~\eqref{eq:ms-residue}, is decomposed on Gegenbauer polynomials by
solving an exact triangular linear system in $z$ (and, for $n\le4$ and
$d=4,\dots,7$, by direct integration), and the resulting couplings are
compared with the residue formulas. The two agree exactly: for
Veneziano, for $k\le6$ with symbolic $d$ and for $k\le10$ in
$d=4,\dots,11$ and $26$; for Virasoro--Shapiro, for even $k\le8$ with
symbolic $d$ and for even $k\le10$ in the same dimensions; for
Matsuda, for $k\le5$ with symbolic $d$ and $\lambda$, and for $k\le8$
at four values of $\lambda$ in the same dimensions.

\begin{figure}[t]
  \centering
  \includegraphics[width=0.45\linewidth]{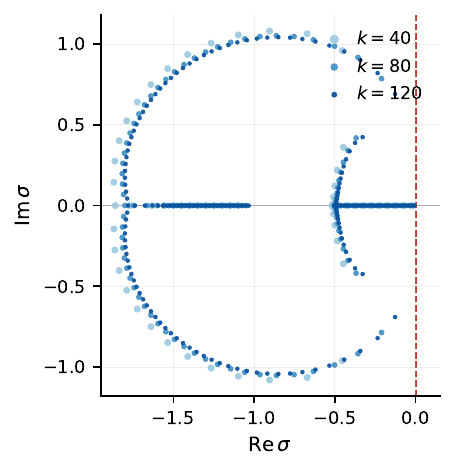}
  \caption{Rescaled zeros $\sigma=J/k=(2t-2-k)/k$ of the stripped
    Virasoro--Shapiro polynomials $\hat p_k^{\mathrm{VS}}$ in $d=4$
    for $k=40,80,120$, computed from exact rational coefficients with
    \texttt{python-flint}. Dashed red line: $\mathrm{Re}\,\sigma=0$,
    the edge of the physical region $J\ge0$.}
  \label{fig:other-amplitudes-zeros}
\end{figure}

\begin{figure}[t]
  \centering
  \includegraphics[width=\linewidth]{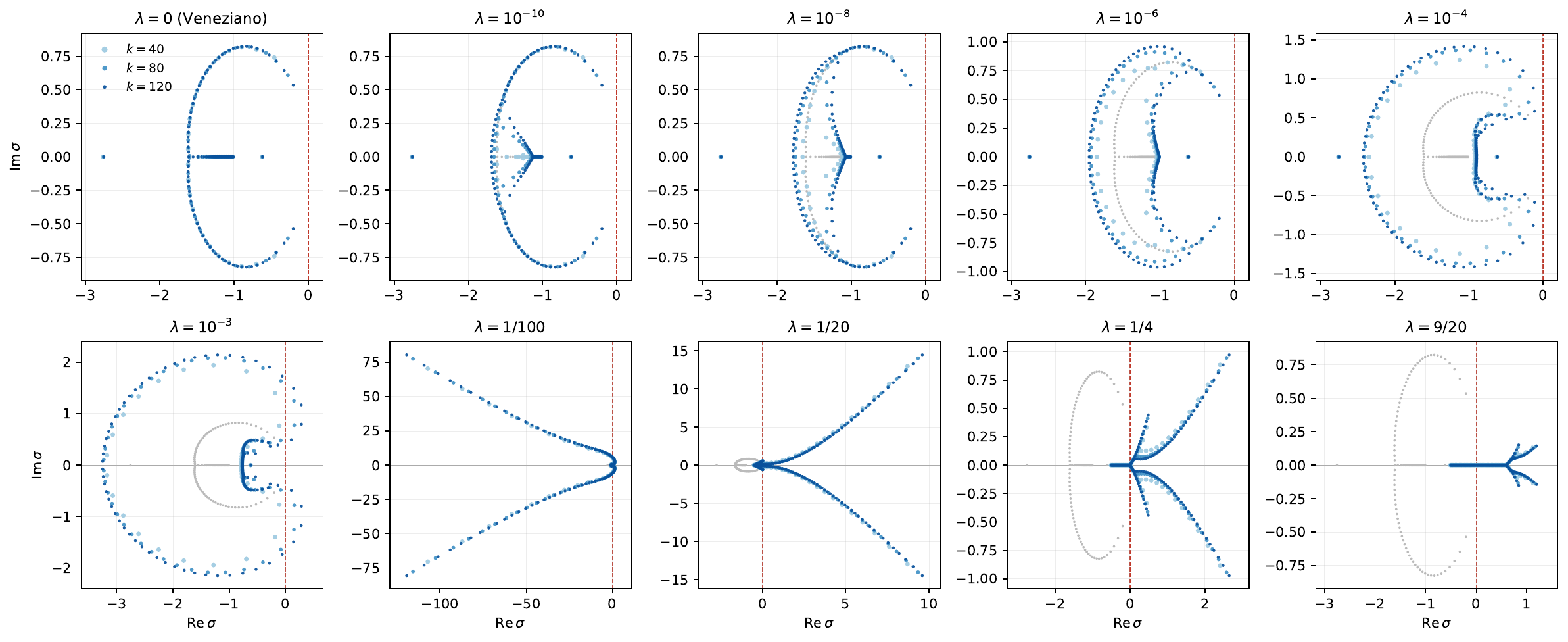}
  \caption{Rescaled zeros $\sigma=J/k=(t-k)/k$ of the stripped Matsuda
    polynomials $\hat p_k^{\mathrm{M}}(t;\lambda)$ in $d=4$ for
    $k=40,80,120$, from $\lambda=0$ (Veneziano) to $\lambda=9/20$.
    Grey: zeros at $\lambda=0$, $k=120$. Dashed red line:
    $\mathrm{Re}\,\sigma=0$. The axes differ from panel to panel and
    are set by the complex zeros; at small $\lambda$, real zeros far on
    the negative axis are not shown.}
  \label{fig:matsuda-zeros}
\end{figure}

\paragraph{Zeros.}
We plot the zeros of the stripped Virasoro--Shapiro polynomials in
$d=4$, at $k=40,80,120$, in the rescaled spin variable
$\sigma=J/k=(2t-2-k)/k$ (Fig.~\ref{fig:other-amplitudes-zeros}). As for Veneziano,
physical spins $J\ge0$ correspond to $\sigma\ge0$, and the couplings
only sample the integers $J$. All the statements below are numerical
observations at these values of $k$; we have not attempted a
saddle-point analysis.
For Virasoro--Shapiro, all zeros have $\mathrm{Re}\,\sigma<0$. The
complex zeros lie on an outer oval, crossing the real axis near
$\sigma\approx-1.80$ and passing near $\sigma\approx-0.85\pm1.04\,i$,
and on a shorter inner arc meeting the real axis near
$\sigma\approx-0.49$. The real zeros form two segments. On
$[-1.78,-1]$ they are close to the negative integers
$t=-1,-2,\dots,-27$ (at $k=120$). On $[-0.50,0)$ they are close to
the half-integers $t\in\mathbb N+\frac12$, i.e.\ to the
wrong-signature spins $J=-1,-3,\dots$. As for Veneziano, all the
coefficients of $\hat p_k^{\mathrm{VS}}\big(\frac{J+k+2}{2}\big)$ in
$J$ are positive, for all even $k\le120$ in $d=4$. For even $k\le16$
they are positive up to $d=15$; at $d=16$ the linear coefficient
$\frac{16-d}{12}$ of $\hat p_2^{\mathrm{VS}}$ vanishes, and it is
negative for $d\ge17$.
For Matsuda, we plot the zeros of $\hat p_k^{\mathrm{M}}(t;\lambda)$
in $d=4$, at $k=40,80,120$, in the rescaled spin variable
$\sigma=J/k=(t-k)/k$, for values of $\lambda$ from $0$ to $\frac9{20}$
(Fig.~\ref{fig:matsuda-zeros}). Again, these are numerical
observations.
Already at $\lambda=10^{-10}$ the Veneziano curve is deformed: its
real segment opens into a wedge, which becomes an inner arc, while the
outer oval grows. From $\lambda\sim 10^{-3}$ on, some complex zeros have
$\mathrm{Re}\,\sigma>0$. By $\lambda=\frac1{100}$ the outer oval has
opened into two complex branches, which then turn towards
$\mathrm{Re}\,\sigma>0$ and shrink as $\lambda$ increases.
The coefficients of $\hat p_k^{\mathrm{M}}(t+k;\lambda)$ in $t$ are
not all positive, even in the range where the numerical tests support
unitarity. The linear coefficient of
$4\hat p_2^{\mathrm{M}}(t+2;\lambda)$ is negative for
$\frac14<\lambda<\frac12$, and at $\lambda=\frac1{16}$ and $\frac18$ a
negative coefficient appears at $k=3$. Therefore, super-unitarity is
not a property of the Matsuda amplitude.

\section{Conclusion}
\label{sec:conclusion}

We have derived a closed-form expression for all the Regge residues
of the Veneziano amplitude, Eqs.~\eqref{eq:beta-final-section}
and~\eqref{eq:pk-section}, together with an integral representation,
Eq.~\eqref{eq:qk-bessel}. We used them to study the growth of the
couplings and the zeros of $q_k(t)$, most of which approach a limit
curve. Several questions remain open.

Firstly, unitarity gives an upper bound on the exponential growth of
the couplings, and the saddle point and the exact couplings indicate
that it is saturated. It would be interesting to prove this, and to
extend it to physical angles, where the residues oscillate, which may
connect the couplings to the zeros.

Secondly, the saddles which give the limit curve were selected
numerically, and it would be important to derive this selection. It
would also be
interesting to obtain the uniform asymptotics that control the
distance of the zeros to the curve and their density along it.

Thirdly, the conjecture of~\cite{Eckner:2024ggx} that $p_k(t+k)$ has
positive coefficients remains unproven. Numerically, it holds for
$3\le d\le9$, becomes marginal in $d=10$ and fails beyond. We hope
that the integral representation Eq.~\eqref{eq:qk-bessel} can serve as
a starting point for a proof.

It would also be interesting to understand what happens to the limit
curve when approaching the boundary of the space of allowed
amplitudes. Indeed, it was observed in numerical bootstrap
studies~\cite{Albert:2022oes,Fernandez:2022kzi,Albert:2023jtd,Albert:2023seb,Albert:2024yap}
that some of the subleading Regge trajectories seem to decouple.
Of course, multiplying a Regge residue by a small number does not
change its zeros. Unfortunately, the number of trajectories
accessible numerically is still too small to investigate this
question.

More generally, how much information on the dynamics is contained in
the limit curve? We find it quite remarkable that already for
$\lambda=10^{-10}$ the zeros of the Matsuda residues differ visibly
from those of the Veneziano amplitude. It would be interesting to
understand the origin of this sensitivity.

Note that these zeros are not immediately related to the zeros of the
amplitude itself discussed in~\cite{Caron-Huot:2016icg}: ours are
zeros of $q_k(t)$ in the rescaled variable $\sigma=t/k$.
Zeros of amplitudes have received further attention recently, after
the discovery of \textit{hidden zeros}~\cite{Arkani-Hamed:2023swr}:
the tree-level amplitudes of the $\mathrm{Tr}\,\phi^3$ theory, of
pions and of gluons, and their stringy versions, vanish when a set of
non-planar Mandelstam invariants is set to zero, and they factorize
close to these
loci~\cite{Cao:2024gln,Arkani-Hamed:2024fyd,Cao:2024qpp}.
These zeros were extended to other theories and related to the double
copy and to the ultraviolet behaviour of the
amplitudes~\cite{Bartsch:2024amu,Li:2024qfp,Rodina:2024yfc,Backus:2025hpn},
studied for string amplitudes~\cite{Chang:2025cqe}, and used as an
input in bootstrap studies of the Veneziano
amplitude~\cite{Berman:2025owb,Saha:2026ftv,Wan:2026pjq,Shao:2026akl,Srisangyingcharoen:2026yql}.
For the Veneziano amplitude~\eqref{eq:vene-ampl}, the zeros of the
amplitude are $s+t=0,1,2,\dots$, where the denominator $1/\Gamma(-s-t)$
vanishes. The residue at $s=n$, a polynomial of degree $n$ in $t$, has
all its zeros on these lines, at $t=-1,\dots,-n$.
This is a cancellation between all the trajectories that contribute at
the level $n$, and no individual $\beta_k(t)$ needs to vanish
there. The zeros studied in this paper are therefore of a different
nature. It would be interesting to understand whether the hidden zeros
constrain the Regge residues $\beta_k(t)$ and their limit curves.

Finally, for leading trajectories, decouplings of a single trajectory
are known: in $\pi^-p\to\pi^0n$, described by the exchange of the
$\rho$ trajectory, the differential cross-section has a dip near
$t\approx-0.55\,\mathrm{GeV}^2$, where
$\alpha_\rho(t)=0$~\cite{Arbab:1966nmh,Collins:1977jy,Mathieu:2015gxa,Nys:2018vck}.
This zero is tied to the signature of the trajectory and to the spin
of the nucleons.
The zeros studied here are of a different kind: they belong to the
daughters, whose contribution is subleading at large $s$, they are not
fixed by signature or spin, and most of them are complex.

\paragraph{Acknowledgements.}
We would like to thank Felipe Figueroa, Yu-tin Huang and Alexander
Zhiboedov for discussions and comments. This work has received funding
from Agence Nationale de la Recherche (ANR), project ANR-22-CE31-0017.

\paragraph{AI statement.}
Parts of the asymptotic analysis of Section~\ref{sec:limit-curve}, the
numerical code used to compute the exact polynomials, their zeros and
the saddle-point data, and parts of the text were developed with the
help of AI assistants (Anthropic's Claude). The closed-form expression
for the Virasoro--Shapiro residues and the recursive formula for the
Matsuda residues in Section~\ref{sec:other-amplitudes} and
Appendix~\ref{app:other-amplitudes} were derived with AI assistance,
reproducing the human method of Section~\ref{sec:residues}, and were
independently verified by the human authors and with exact rational
arithmetic by Gegenbauer projection of the pole residues in the
ancillary Mathematica file
\texttt{other\_amplitudes\_residues.wl}. The authors take full
responsibility for the content. AIs (Opus 5.5 and Astra 6.2) were also
used to edit some parts of the text and bibliographical searches.

\appendix

\section{Numerical selection of the saddles for the limit curve}
\label{app:saddle-selection}
\begin{figure}[h]
  \centering
  \includegraphics[width=0.5\linewidth]{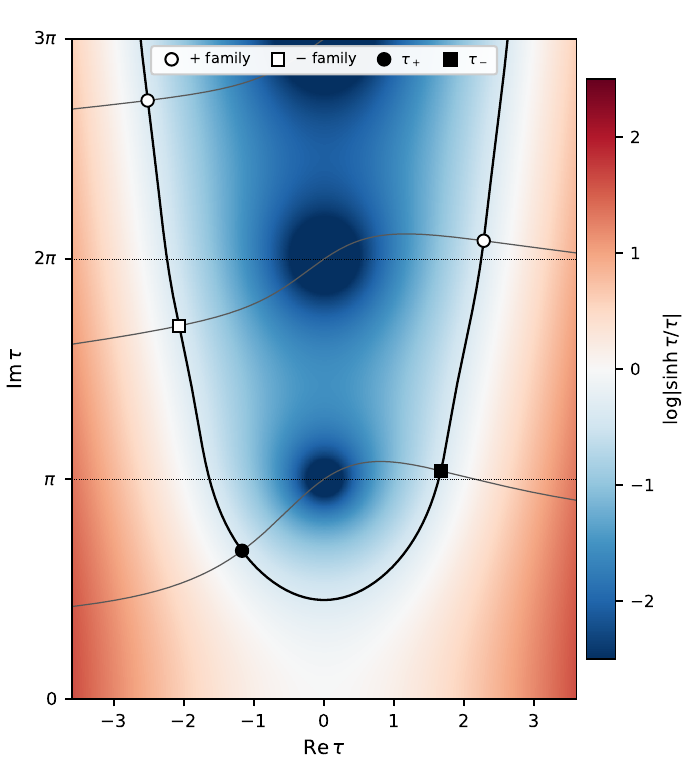}
  \caption{The saddle equation Eq.~\eqref{eq:master} in the upper half
    of the $\tau$ plane, at $\sigma=-0.867+0.824\,i$ (fourth row of
    Tab.~\ref{tab:saddles}). On the black line,
    $|\sinh\tau/\tau|=|(1+\sigma)/\sigma|$. On the grey lines, the
    ratio of $\sinh\tau/\tau$ to $(1+\sigma)/\sigma$ is real. The
    roots are the crossings where this ratio is $+1$ ($+$ family,
    circles) or $-1$ ($-$ family, squares). Filled symbols: the two
    selected saddles $\tau_+$ and $\tau_-$. The roots in the lower half
    plane are obtained by $\tau\to-\tau$.}
  \label{fig:tau-plane}
\end{figure}

\begin{figure}[h]
  \centering
  \includegraphics[width=0.93\linewidth,height=0.80\textheight,keepaspectratio]{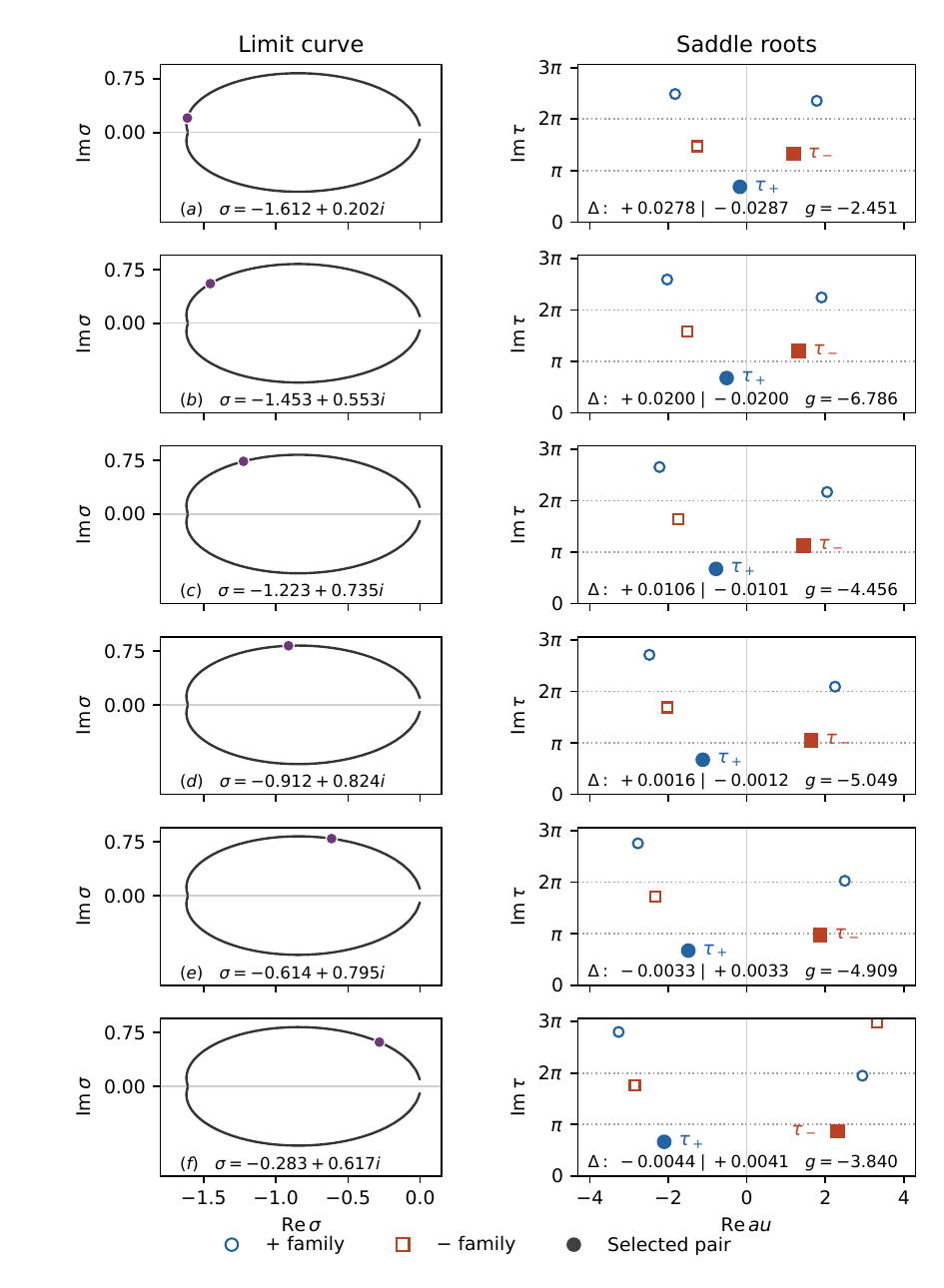}
  \caption{Six points on the curve $\mathcal C$ (left panels) and,
    for each of them, the roots of Eq.~\eqref{eq:master} found in
    $0<\mathrm{Im}\,\tau<3\pi$ (right panels), one representative per
    pair $\tau,-\tau$. Filled symbols mark the two selected saddles,
    $\tau_+$ and $\tau_-$; the signs label the families. Each right
    panel gives $\Delta=\mathrm{Re}(\Phi_+(\sigma)-\Phi_-(\sigma))$ at $\sigma-0.02$
    and $\sigma+0.02$: its sign change shows which of the two saddles
    has the larger real action on each side. $g$ is the common real
    action minus the largest real action among the other roots shown;
    it depends on the branch prescription for the logarithms.}
  \label{fig:appendix-saddles}
\end{figure}

\paragraph{Which saddles give the curve.}
Finding the saddles is easy; the difficulty is to know which of them
contribute, i.e.\ which $C_j$ in Eq.~\eqref{eq:saddle-sum} are
nonzero. This would require deforming the contour of
Eq.~\eqref{eq:qk-bessel} through the saddles, which we have not
done.
Instead, we identify the dominant saddles numerically, and state the
result so that it can be reproduced. At each $\sigma$ of a grid in
$[-3,0.3]\times[0.02,1.1]$ (the lower half-plane follows by complex
conjugation, $q_k(t)$ being real for real $t$) we search for solutions
of Eq.~\eqref{eq:master} with $|\mathrm{Im}\,\tau|<3\pi$ and their
actions Eq.~\eqref{eq:action}. We compare them with the exact value of
$|q_k(k\sigma)|$ at $k=140$, evaluated from the exact rational
coefficients of $q_{140}(t)$ (with $4k+50$ significant digits, because of
large cancellations). For a dominant saddle we expect, by
Eq.~\eqref{eq:saddle-sum},
\begin{equation}
  \mathrm{Re}\,\Phi_\eta(\tau_*)+\mathrm{Re}\left[\left(\sigma+\tfrac12\right)\log\left(\sigma+\tfrac12\right)-\sigma-\tfrac12-\log2\right]
  =\frac1k\log|q_k(k\sigma)|-\frac12\log k+O\!\left(\frac{\log k}{k}\right).
  \label{eq:matching}
\end{equation}
We take steps of $0.05$ and $0.04$ along the real and
imaginary axes. We evaluate Eq.~\eqref{eq:action} with principal
logarithms and allow shifts of its real part by
$2\pi j\,\mathrm{Im}\,\sigma$, $j=-2,\dots,2$. On the right-hand
side of Eq.~\eqref{eq:matching} we include a finite-$k$ correction
$+(\log k)/(2k)$. The smallest absolute difference over the saddles
and shifts has median $0.00345$ over the $1876$ points. It exceeds
$0.03$ only at $\sigma=-2.80+0.02\,i$ and $-2.75+0.02\,i$.
Fig.~\ref{fig:tau-plane} shows Eq.~\eqref{eq:master} in the $\tau$
plane at one point of the curve. The function $\sinh\tau/\tau$ is
entire, so that this picture has no branch cuts: the cuts only enter
through the actions, Eq.~\eqref{eq:action}. The roots at six points of
the curve are shown in Fig.~\ref{fig:appendix-saddles}.

\begin{figure}[H]
  \centering
  \includegraphics[width=0.7\linewidth]{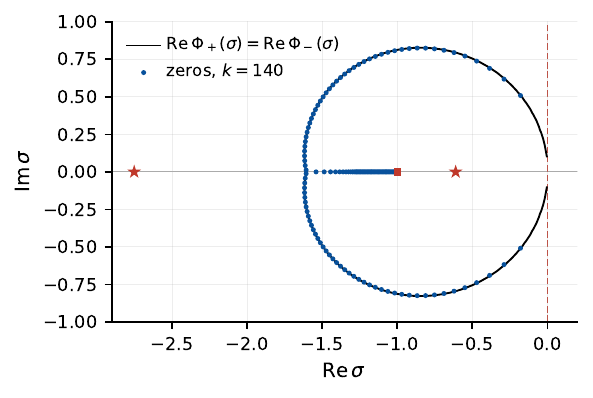}
  \caption{Rescaled zeros $\sigma=t/k$ of $q_{140}(t)$ in $d=4$ (dots)
    and the curve
    $\mathrm{Re}\,\Phi_+(\sigma)=\mathrm{Re}\,\Phi_-(\sigma)$ (black
    line, computed on a grid with
    $|\mathrm{Im}\,\sigma|\ge0.02$). Stars: saddle at a zero of
    $S(\tau)$; square: $\sigma=-1$.  Compared
    with Fig.~\ref{fig:zeros}, which shows the zeros only, this figure
    adds the curve numerically computed from the two selected saddles
    and the special points of Eq.~\eqref{eq:master}: it compares the
    saddle-point prediction with the exact zeros.}
  \label{fig:limit-curve}
\end{figure}

The comparison suggests the following picture. Outside the
closed curve of Fig.~\ref{fig:limit-curve} we take as dominant saddle
$\tau_+$, the solution of the $+$ family in the strip
$0<\mathrm{Im}\,\tau<\pi$ (filled circle in Fig.~\ref{fig:tau-plane};
along the curve, $\mathrm{Im}\,\tau_+\simeq2.1$). Inside the curve, we take as
dominant saddle, $\tau_-$, a solution of the $-$ family (filled
square in Fig.~\ref{fig:tau-plane}). It lies in
$\pi<\mathrm{Im}\,\tau<2\pi$ for $\mathrm{Re}\,\sigma$ negative
enough, as in Fig.~\ref{fig:tau-plane} where it is just above the line
$\mathrm{Im}\,\tau=\pi$, and crosses into $0<\mathrm{Im}\,\tau<\pi$
further right. The open symbols of Fig.~\ref{fig:tau-plane} are the
roots that are not selected. For
complex $\sigma$ this crossing does not happen at
$\mathrm{Re}\,\sigma=-1$: along the curve it happens between
$\mathrm{Re}\,\sigma\simeq-0.87$ and $-0.62$
(Tab.~\ref{tab:saddles}). We denote by $\Phi_\pm(\sigma)$ their
actions. The curve $\mathcal C$ of Eq.~\eqref{eq:curve} is the
boundary between the two regions. It is a closed curve through
$\sigma=0$, crossing the negative real axis at $\sigma_L\simeq-1.6085$
and passing through $\sigma\simeq-0.85\pm0.82\,i$.

Tab.~\ref{tab:saddles} gives $\tau_\pm$ at a few zeros of $q_{140}(t)$ on
the curve, with the common value of $\mathrm{Re}\,\Phi_\pm(\sigma)$. Its
six rows are close to the six points (a) to (f) of
Fig.~\ref{fig:appendix-saddles}. From any
entry, both saddles can be followed continuously in $\sigma$ by
Newton's method on Eq.~\eqref{eq:master}, and the curve traced. The
logarithms in Eq.~\eqref{eq:action} must be followed continuously
along the way. With principal logarithms and
$\eta S(\tau_*)=\pm\sigma\cosh\tau_*$, Eq.~\eqref{eq:action} gives the
values of the table directly, except for $\tau_-$ in the first two
rows, where $\mathrm{Re}\,\Phi_-(\sigma)$ must be shifted by
$+2\pi\,\mathrm{Im}\,\sigma$ (the branch of
$\log(\tau/\sinh\tau)$ continued from the neighbouring rows).
\begin{table}[h]
  \centering
  \begin{tabular}{cccc}
    \hline
    $\sigma$ (zero of $q_{140}(t)$) & $\tau_+$ (outside) & $\tau_-$ (inside) & $\mathrm{Re}\,\Phi_\pm(\sigma)$\\
    \hline
    $-1.612+0.202\,i$ & $-0.175+2.150\,i$ & $1.189+4.161\,i$ & $-1.462$\\
    $-1.452+0.553\,i$ & $-0.514+2.125\,i$ & $1.322+3.785\,i$ & $-0.324$\\
    $-1.221+0.735\,i$ & $-0.785+2.120\,i$ & $1.455+3.545\,i$ & $0.260$\\
    $-0.867+0.824\,i$ & $-1.171+2.118\,i$ & $1.667+3.261\,i$ & $0.654$\\
    $-0.622+0.795\,i$ & $-1.479+2.113\,i$ & $1.857+3.063\,i$ & $0.761$\\
    $-0.289+0.617\,i$ & $-2.093+2.091\,i$ & $2.294+2.727\,i$ & $0.768$\\
    \hline
  \end{tabular}
  \caption{The two saddles whose actions Eq.~\eqref{eq:action} have
    equal real part on the limit curve, at zeros of $q_{140}(t)$
    ($d=4$). $\tau$ and $-\tau$ have the same $\mathrm{Re}\,\Phi_\eta(\tau)$. In
    the last two rows $\tau_-$ has crossed into the strip
    $0<\mathrm{Im}\,\tau<\pi$. The two values of
    $\mathrm{Re}\,\Phi_\pm(\sigma)$ agree to $2\times10^{-3}$.}
  \label{tab:saddles}
\end{table}

Figure~\ref{fig:appendix-saddles} shows how the two selected roots
move along the upper half of the curve, from (a) to (f): $\tau_+$
(filled circle) moves to the left at nearly constant
$\mathrm{Im}\,\tau$, while $\tau_-$ (filled square) moves to the right
and down. In particular, $\tau_-$ crosses the boundary
$\mathrm{Im}\,\tau=\pi$ between rows (d) and (e).

On the branches used in the figure, one of the other roots has a
larger real action than the selected pair ($g<0$ in all the right
panels of Fig.~\ref{fig:appendix-saddles}). The agreement with the
exact polynomials suggests that it does not contribute.

\paragraph{The real segment.}
The real zeros on $[\sigma_L,-1]$ are not on $\mathcal C$: in
Fig.~\ref{fig:limit-curve} they are the dots on the real axis between
the left end of the curve and the square. They come from a different
pair of contributions. Since $q_k(t)$ is real for real $t$, the
contributing saddles come in complex-conjugate pairs (up to
$\tau\to-\tau$).

\paragraph{Special points.} Several features of the zero
distribution are explained by special points of Eq.~\eqref{eq:master},
given by explicit equations (they are marked in
Fig.~\ref{fig:limit-curve}):
\begin{itemize}
\item $\sigma=-1$ (square), where the saddles of all strips approach the branch points $\tau=i\pi\ell$;
\item two points (stars) where a saddle with $|\mathrm{Im}\,\tau|<\pi$ coincides with a zero of $S(\tau)$ ($\tau_*=\pm i\pi/2$): $\sigma=-\pi/(\pi\mp2)\simeq-2.752,\,-0.611$. Near these lie the two real zeros that are not on the segment $[\sigma_L,-1]$.
\end{itemize}

\paragraph{Comparison with the exact zeros.}
Fig.~\ref{fig:limit-curve} compares the curve with the exact zeros of
$q_{140}(t)$. All 88 complex zeros lie within $0.025$ of the curve
(median distance $0.011$). The curve is traced from
Eq.~\eqref{eq:master} and Eq.~\eqref{eq:action} alone, but the choice
of the two saddles was fixed by comparison with $|q_{140}(t)|$, so that
this is a consistency check.

\section{Degree of $p_k(t)$}
\label{app:bernoulli}

In this appendix we prove that $\deg p_k(t)=2\lfloor k/2\rfloor$ and
compute the leading coefficient of $p_k(t)$. In
Eq.~\eqref{eq:pk-section} the prefactors are explicit, and the only
non-trivial input is the degree in $t$ of $B_n^{(t+1)}(t/2)$, where
$t$ appears both in the argument and in the superscript.

By the generating series Eq.~\eqref{eq:gen-bernoulli-def}, we have
\begin{equation}
  B_n^{(\mu)}(x)=\sum_{m=0}^{n}\binom nm\,B_m^{(\mu)}(0)\,x^{n-m}\,,
  \label{eq:Bn-mu-x}
\end{equation}
where $B_m^{(\mu)}(0)$ is a polynomial of degree $m$ in
  $\mu$~\cite[\S24.16(i)]{DLMF},~\cite{Norlund:1924}. Hence
  $B_n^{(\mu)}(x)$ is a polynomial of degree $n$ in $x$, whose
  coefficients are polynomials in $\mu$. The first few read
\begin{equation}
\begin{aligned}
B_{0}^{(\mu)}(x) &= 1, \\[3pt]
B_{1}^{(\mu)}(x) &= x - \frac{\mu}{2}, \\[3pt]
B_{2}^{(\mu)}(x) &= x^{2} - \mu x + \frac{\mu^{2}}{4} - \frac{\mu}{12}, \\[3pt]
B_{3}^{(\mu)}(x) &= x^{3} - \frac{3}{2}\mu x^{2}
+ 3\!\left(-\frac{\mu}{12} + \frac{\mu^{2}}{4}\right)\!x
+ \frac{\mu^{2}}{8} - \frac{\mu^{3}}{8}, \\[3pt]
B_{4}^{(\mu)}(x) &= x^{4}
- 2\mu x^{3}
+ 6\!\left(-\frac{\mu}{12} + \frac{\mu^{2}}{4}\right)\!x^{2}
+ 4\!\left(\frac{\mu^{2}}{8} - \frac{\mu^{3}}{8}\right)\!x
+ \frac{\mu^{4}}{16} - \frac{\mu^{3}}{8} + \frac{\mu^{2}}{48} + \frac{\mu}{120}.
\end{aligned}
\end{equation}
Setting $\mu=t+1$ and $x=t/2$, one could expect a polynomial of
  degree $n$ in $t$. The degree is in fact lower: as we now show,
  $\deg B_n^{(t+1)}(t/2)=\lfloor n/2\rfloor$. The first few read
\begin{equation}
\label{eq:Bn-list}
\begin{aligned}
B_{0}^{(t+1)}\!\left(\tfrac{t}{2}\right) &= 1, \\[3pt]
B_{1}^{(t+1)}\!\left(\tfrac{t}{2}\right) &= -\tfrac{1}{2}, \\[3pt]
B_{2}^{(t+1)}\!\left(\tfrac{t}{2}\right) &= -\tfrac{t}{12} + \tfrac{1}{6}, \\[3pt]
B_{3}^{(t+1)}\!\left(\tfrac{t}{2}\right) &= \tfrac{t}{8}, \\[3pt]
B_{4}^{(t+1)}\!\left(\tfrac{t}{2}\right) &= \tfrac{t^{2}}{48} - \tfrac{3t}{40} - \tfrac{1}{30}, \\[3pt]
B_5^{(t+1)}\!\left(\tfrac{t}{2}\right) & = - \tfrac{5 t^2}{96}-\tfrac t{48}.
\end{aligned}
\end{equation}
At $\mu=t+1$ and $x=t/2$, the generating series
Eq.~\eqref{eq:gen-bernoulli-def} factorizes as
\begin{equation}
\label{eq:conv-series}
\frac{y^{t+1}}{(e^y-1)^{t+1}}e^{y \tfrac t 2} = \frac{y}{e^y-1}\frac{y^t}{(2\sinh(y/2))^t}\,.
\end{equation}
The first factor is the generating series of the Bernoulli numbers
$B_m=B_m^{(1)}(0)$, with $B_0=1$ and $B_1=-\frac12$. Only the second
factor depends on $t$. It is even in $y$, and we write its expansion
as
\begin{equation}
\label{eq:D-gen-ser}
\frac{y^t}{(2\sinh(y/2))^t} = \sum_{n\geq0} \frac{(-1)^n}{(2n)!} D_{2n}(t)\, y^{2n}\,,
\end{equation}
which defines the polynomials $D_{2n}(t)$. By
Eq.~\eqref{eq:gen-bernoulli-def}, they are
$D_{2n}(t)=(-1)^nB_{2n}^{(t)}(t/2)$. The first few are $D_0(t)=1$,
$D_2(t)=t/12$, $D_4(t)=t^2/48+t/120$.
The degree of $D_{2n}(t)$ is $n$. Indeed,
$y/(2\sinh(y/2))=1-y^2/24+O(y^4)$, so that its $t$-th power is
$\exp\big[t\,(-y^2/24+O(y^4))\big]$. The coefficient of $y^{2n}$ is
then a polynomial of degree at most $n$ in $t$, and its term of degree
$n$ comes from $e^{-ty^2/24}$ only. Hence the leading coefficient of
$D_{2n}(t)$ is $(2n)!/(24^n\,n!)\neq0$.

Taking the product of the two series in Eq.~\eqref{eq:conv-series}, we
obtain
\begin{equation}
\label{eq:Bn-Dn}
B_n^{(t+1)}(t/2) = \sum_{m=0}^{\lfloor n/2\rfloor} {{n}\choose{2m}} B_{n-2m}(-1)^m D_{2m}(t)\,.
\end{equation}
The term of highest degree in this sum is the one with
$m=\lfloor n/2\rfloor$. It is $D_n(t)$ multiplied by $B_0=1$ for even
$n$, and $D_{n-1}(t)$ multiplied by $nB_1=-n/2$ for odd $n$. Both are
of degree $\lfloor n/2\rfloor$ with a non-zero coefficient, which
proves the statement on the degree of $B_n^{(t+1)}(t/2)$. The leading
coefficients are
\begin{equation}
  B_{2q}^{(t+1)}(t/2)=(-1)^q\frac{(2q)!}{24^q\,q!}\,t^q+\dots\,,
  \qquad
  B_{2q+1}^{(t+1)}(t/2)=(-1)^{q+1}\frac{(2q+1)!}{2\cdot24^q\,q!}\,t^q+\dots
  \label{eq:Bn-leading}
\end{equation}

\paragraph{Degree of $p_k(t)$.} In Eq.~\eqref{eq:pk-section}, the $n$-th term of the sum has degree $2n+2(\lfloor k/2\rfloor-n)=2\lfloor k/2\rfloor$, from $t^{2n}$, from the Pochhammer symbol and from $B_{k-2n}^{(t+1)}(t/2)$ respectively. All terms therefore have the same degree, and $\deg p_k=2\lfloor k/2\rfloor$ requires that their leading coefficients do not cancel. Inserting Eq.~\eqref{eq:Bn-leading}, the sum of leading coefficients reduces, with $j=\lfloor k/2\rfloor$, to $\sum_{n=0}^{j}\frac{(-3/2)^n}{n!(j-n)!}=\frac{(-1/2)^{j}}{j!}$, and one finds
\begin{equation}
  p_k(t)=\big(1+(k\bmod 2)\big)\,\frac{3^{-\lfloor k/2\rfloor}}{\lfloor k/2\rfloor!}\,t^{2\lfloor k/2\rfloor}+\dots
  \label{eq:pk-leading}
\end{equation}
The leading coefficient is non-zero, positive and independent of $d$, so $\deg p_k(t)=2\lfloor k/2\rfloor$ exactly. It is also the leading coefficient of the shifted polynomial $p_k(t+k)$, in agreement with Eq.~\eqref{eq:pk-first}: $1/3$, $2/3$, $1/18$, $1/9$ for $k=2,3,4,5$.

\section{\texorpdfstring{Details for the Virasoro--Shapiro and Matsuda residues}{Details for the Virasoro-Shapiro and Matsuda residues}}
\label{app:other-amplitudes}

In this appendix we give the full definitions of the polynomials
$p_k^{\mathrm{VS}}(t)$ and $p_k^{\mathrm{M}}(t;\lambda)$ entering
Eqs.~\eqref{eq:beta-vs} and~\eqref{eq:beta-ms}, and list the first
few explicit polynomials. The derivations follow Sec.~\ref{sec:residues}
step by step, and we only give the steps that differ. Throughout,
$c=(d-1)/2$ and $x=s+t/2=zt/2$.
Beyond the levels checked in Sec.~\ref{sec:other-amplitudes}, the two
residue formulas rest on these derivations.

\paragraph{Virasoro--Shapiro.}
The smooth function that interpolates the residues of
Eq.~\eqref{eq:vs-residue} is
$D_{\mathrm{VS}}(s,t)=\pi\,\Gamma(s+t)^2/(\Gamma(s+1)^2\Gamma(t+1)^2)$.
It is the square of a ratio of Gamma functions, whose asymptotic
expansion in $x=s+t/2$
reads~\cite[Eqs.~5.11.13 and~5.11.17]{DLMF}
\begin{equation}
  \frac{\Gamma(x+t/2)}{\Gamma(x+1-t/2)}
  \approx
  x^{t-1}\sum_{j=0}^{+\infty}
  \binom{t-1}{j}B_j^{(t)}\!\left(\frac{t}{2}\right)x^{-j}\,.
  \label{eq:vs-gamma-ratio}
\end{equation}
By Eq.~\eqref{eq:gen-bernoulli-def}, the generating function of
$B_j^{(t)}(t/2)$ is
$e^{\frac{t}{2}y}(y/(e^y-1))^t=((y/2)/\sinh(y/2))^t$, which is even in
$y$. Hence $B_j^{(t)}(t/2)=0$ for all odd $j$.
Squaring Eq.~\eqref{eq:vs-gamma-ratio} gives
\begin{equation}
  D_{\mathrm{VS}}(s(z),t)
  \approx
  \frac{\pi}{\Gamma(t+1)^2}\,x^{2t-2}
  \sum_{m=0}^{+\infty}C_m^{\mathrm{VS}}(t)\,x^{-m}\,,
  \label{eq:vs-disc-expansion}
\end{equation}
where
\begin{equation}
  C_m^{\mathrm{VS}}(t)
  =
  \sum_{j=0}^{m}\binom{t-1}{j}\binom{t-1}{m-j}
  B_j^{(t)}\!\left(\frac{t}{2}\right)
  B_{m-j}^{(t)}\!\left(\frac{t}{2}\right)\,.
  \label{eq:vs-Cm}
\end{equation}
For odd $m$, one of $j$ and $m-j$ is odd in each term, so that
$C_m^{\mathrm{VS}}(t)=0$.
Convolving with the hypergeometric series
Eq.~\eqref{eq:hypergeom-expansion-section} in Eq.~\eqref{eq:FG-vs} and
setting $J=2t-2-k$ gives Eq.~\eqref{eq:beta-vs} with
\begin{equation}
  p_k^{\mathrm{VS}}(t)
  =
  \sum_{n=0}^{\lfloor k/2\rfloor}
  \frac{\left(2t-2-k+\frac{d-1}{2}+n\right)_{\lfloor k/2\rfloor-n}\,(2t-1-k)_{2n}}{4^n\,n!}\,
  C_{k-2n}^{\mathrm{VS}}(t)\,2^{k-2n}\,t^{2n}\,.
  \label{eq:Pvs-def}
\end{equation}
Since $C_{k-2n}^{\mathrm{VS}}(t)=0$ when $k$ is odd, we obtain
$p_k^{\mathrm{VS}}(t)=0$ and $\beta_k^{(+)}(t)=0$ for all odd $k$.

\paragraph{Matsuda amplitude.}
At $s=n$, Eq.~\eqref{eq:ms-residue} gives
$\pi R_n^{\mathrm{M}}(t;\lambda)=D(n,t)\,{}_2F_1(-n,-t;\frac{1-n-t}{2};\lambda)$,
where $D(s,t)$ is the function of Eq.~\eqref{eq:vene-disc} for the
Veneziano amplitude, whose expansion in $x=s+t/2=zt/2$ is
Eq.~\eqref{eq:disc-result-section}.
We expand at fixed $j$ and sum the coefficients formally.
For the hypergeometric factor, writing $s=x-t/2$, the $j$-th term of
the series contains the ratio
\begin{equation}
\begin{aligned}
  \frac{(-s)_j}{\big(\frac{1-s-t}{2}\big)_j}
  &=
  2^j\prod_{i=0}^{j-1}\frac{1-(i+t/2)/x}{1-(2i+1-t/2)/x}\\
  &=
  2^j\exp\!\left(\sum_{p=1}^{+\infty}\frac{S_p(j,t)}{p}\,x^{-p}\right)
  =
  2^j\sum_{m=0}^{+\infty}E_m(j,t)\,x^{-m}\,,
\end{aligned}
\label{eq:ms-ratio}
\end{equation}
where $S_p(j,t)=\sum_{i=0}^{j-1}\big[(2i+1-\frac{t}{2})^p-(i+\frac{t}{2})^p\big]$
is a polynomial in $(j,t)$ of total degree $p+1$, and $E_m(j,t)$ is
defined recursively by $E_0=1$ and
$E_m=\frac{1}{m}\sum_{p=1}^{m}S_p E_{m-p}$.
The first line of Eq.~\eqref{eq:ms-ratio} is the definition of the
Pochhammer symbols~\cite[Eq.~5.2.4]{DLMF}, the second line uses the
series of the logarithm~\cite[Eq.~4.6.1]{DLMF}, and the recursion for
$E_m(j,t)$ follows from differentiating the exponential with respect
to $1/x$.
Summing over $j$ for
$|\lambda|<\frac12$ with $u=\frac{2\lambda}{1-2\lambda}$ uses the
identity, which was found by Claude Opus~5.5,
\begin{equation}
  \sum_{j=0}^{+\infty}\frac{(-t)_j\,(2\lambda)^j}{j!}\,j^q
  =
  (1-2\lambda)^t\sum_{r=0}^{q}S(q,r)\,(-t)_r\,u^r\,,
  \label{eq:ms-stirling}
\end{equation}
where $S(q,r)$ are the Stirling numbers of the second kind.
It follows from the binomial series~\cite[Eq.~4.6.7]{DLMF},
differentiated $r$ times, and from the expansion of $j^q$ in falling
factorials~\cite[Eq.~26.8.10]{DLMF}.
Applying Eq.~\eqref{eq:ms-stirling}
term by term to $E_m(j,t)=\sum_q e_{m,q}(t) j^q$ yields the polynomial
$f_m(t;u)$ in
${}_2F_1(-s,-t;\frac{1-s-t}{2};\lambda)\approx(1-2\lambda)^t\sum_{m\ge0}f_m(t;u)\,x^{-m}$,
with $f_0=1$.
The product of the two expansions has coefficients
\begin{equation}
  C_m^{\mathrm{M}}(t;\lambda)
  =
  \sum_{\ell=0}^{m}\frac{(-t)_\ell}{\ell!}\,
  B_\ell^{(t+1)}\!\left(\frac{t}{2}\right)f_{m-\ell}(t;u)\,,
  \label{eq:ms-Cm}
\end{equation}
and convolving with Eq.~\eqref{eq:hypergeom-expansion-section} at
$J=t-k$ gives Eq.~\eqref{eq:beta-ms} with
$\hat p_k^{\mathrm{M}}(t;\lambda)=p_k^{\mathrm{M}}(t;\lambda)/(t-k+1)_k$
for $k\ge1$, where
\begin{equation}
  p_k^{\mathrm{M}}(t;\lambda)
  =
  \sum_{n=0}^{\lfloor k/2\rfloor}
  \frac{\left(t-k+\frac{d-1}{2}+n\right)_{\lfloor k/2\rfloor-n}\,(t-k+1)_{2n}}{4^n\,n!}\,
  C_{k-2n}^{\mathrm{M}}(t;\lambda)\,2^{k-2n}\,t^{2n}\,.
  \label{eq:Pms-def}
\end{equation}
In the case of the Matsuda amplitude, we have only obtained a
recursive formula for $p_k^{\mathrm{M}}(t;\lambda)$.
For $\lambda\neq0$ we have not proven that $(t-k+1)_k$ divides
  $p_k^{\mathrm{M}}(t;\lambda)$; we checked it for $k\le8$ with
  symbolic $d$ and $\lambda$, and in $d=4$ up to $k=120$ at the values
  of $\lambda$ of Fig.~\ref{fig:matsuda-zeros}.
For $k=1$ (any $d$) and $k=2$ ($d=4$), in the shifted variable
$t+k$, the normalized polynomials
$2^k\hat p_k^{\mathrm{M}}(t+k;\lambda)$ (which reduce to $p_k(t+k)$ of Eq.~\eqref{eq:pk-first} at $\lambda=0$)
read
\begin{equation}
\begin{aligned}
  2\,\hat p_1^{\mathrm{M}}(t+1;\lambda)
  &=
  2+\frac{8\lambda(1-\lambda)}{(1-2\lambda)^2}\,t\,,\\
  4\,\hat p_2^{\mathrm{M}}(t+2;\lambda)\Big|_{d=4}
  &=
  \frac{32\lambda^2(1-\lambda)^2}{(1-2\lambda)^4}\,t^3
  +\frac{1-8\lambda+72\lambda^2-128\lambda^3+64\lambda^4}{3(1-2\lambda)^4}\,t^2\\
  &\quad
  +\frac{(3-4\lambda)(1-4\lambda)(1+8\lambda-8\lambda^2)}{(1-2\lambda)^4}\,t
  +\frac{4(1+8\lambda-8\lambda^2)}{(1-2\lambda)^2}\,.
\end{aligned}
\label{eq:Pms-first}
\end{equation}
From the linear term in $t$ of the second line, coefficient positivity
at $k=2$ in $d=4$ becomes marginal at $\lambda=\frac14$ and fails for
$\frac14<\lambda<\frac12$.

\bibliographystyle{JHEP}
\bibliography{biblio} 

\end{document}